\documentclass{SciPost}
\providecolor{scipostblue}{HTML}{0019A2}

\hypersetup{
 colorlinks,
 linkcolor={red!50!black},
 citecolor={blue!50!black},
 urlcolor={blue!80!black}
}

\usepackage[bitstream-charter]{mathdesign}
\usepackage{mathrsfs}
\usepackage{bm}
\DeclareSymbolFont{usualmathcal}{OMS}{cmsy}{m}{n}
\DeclareSymbolFontAlphabet{\mathcal}{usualmathcal}

\fancypagestyle{SPstyle}{
\fancyhf{}
\lhead{\colorbox{scipostblue}{\bf \color{white} ~SciPost Physics }}
\rhead{{\bf \color{scipostdeepblue} ~Submission }}

\fancyfoot[C]{\textbf{\thepage}}
}

\newcommand{\id}{\mathbf 1}
\newcommand{\vect}[1]{\bm{#1}}

\begin{document}

\pagestyle{SPstyle}

\begin{center}{\Large \textbf{\color{scipostdeepblue}{
Exact solution of the time-dependent Schrödinger equation for a three-component pairing model with $1/t$ coupling
}}}\end{center}

\begin{center}\textbf{
Pradip Kattel\textsuperscript{1$\star$},
Abay Zhakenov\textsuperscript{2},
Natan Andrei\textsuperscript{2} and
Emil Yuzbashyan\textsuperscript{2}
}\end{center}

\begin{center}
{\bf 1} Department of Quantum Matter Physics, University of Geneva, Quai Ernest-Ansermet 24, 1211 Geneva, Switzerland

{\bf 2} Department of Physics and Astronomy, Center for Materials Theory, Rutgers University, Piscataway, New Jersey 08854, USA
\\
$\star$ \href{mailto:pradip.kattel@unige.ch}{\small pradip.kattel@unige.ch}
\end{center}

\section*{\color{scipostdeepblue}{Abstract}}
\textbf{\boldmath{
We study the nonequilibrium dynamics of a three-species reduced Bardeen--Cooper--Schrieffer model with inverse-time pairing, $g(t)=1/(\nu t)$. We obtain an exact many-body solution of the time-dependent Schr\"odinger equation by embedding the Richardson--Gaudin construction in a compatible Gaudin--Knizhnik--Zamolodchikov system. The wavefunction is given by a contour integral with the nested root structure of the stationary solution. Local level parities are conserved, so states with different parity patterns belong to different dynamical sectors. A finite-size sector yields an integrable four-state hyperbolic Landau--Zener model, for which we obtain transition probabilities from the strong-coupling ground state.}}

\vspace{\baselineskip}

\noindent\textcolor{white!90!black}{%
\fbox{\parbox{0.975\linewidth}{%
\textcolor{white!40!black}{\begin{tabular}{@{}l@{\hspace{0.03\linewidth}}l@{}}%
 \begin{minipage}{0.63\linewidth}%
 {\small Copyright attribution to authors. \newline
 This work is a submission to SciPost Physics. \newline
 License information to appear upon publication. \newline
 Publication information to appear upon publication.}
 \end{minipage} & \begin{minipage}{0.34\linewidth}
 {\small Received Date \newline Accepted Date \newline Published Date}%
 \end{minipage}
\end{tabular}}
}}
}

\vspace{10pt}
\noindent\rule{\textwidth}{1pt}
\tableofcontents
\noindent\rule{\textwidth}{1pt}
\vspace{10pt}

\section{Introduction}
\label{sec:introduction}

Pairing Hamiltonians are one of the few interacting many-body problems for which exact results can be obtained beyond the mean-field approximation. The reduced Bardeen--Cooper--Schrieffer (BCS) Hamiltonian is a well-known example. Richardson solved the conventional two-component model exactly, writing its eigenstates in terms of collective pair operators whose spectral parameters satisfy a set of coupled nonlinear equations~\cite{Richardson1964,Richardson1965II}. This solution can be formulated within the Richardson--Gaudin construction, where a family of commuting Gaudin charges determines the stationary spectrum and its eigenstates~\cite{Gaudin1976,Sklyanin1989Gaudin,Dukelsky2004,Gaudin2014Bethe}.

The situation changes when the pairing strength becomes time dependent. The stationary Gaudin charges by themselves do not determine the quantum evolution, so an additional structure is needed to incorporate time into the integrable description. Such a construction exists for the inverse-time protocol \(g(t)=\frac{1}{\nu t}\). In this case, the Gaudin charges can be embedded into a compatible differential system that includes the physical time evolution, giving an exact nonautonomous quantum solution~\cite{Sinitsyn2018,Yuzbashyan2018}.

Having an exact time-dependent many-body solution makes it possible to compare the quantum dynamics directly with mean-field theory. For the two-component model, mean-field theory is exact for local observables in the thermodynamic limit, including dynamics far from equilibrium~\cite{Zabalo2022}. Its validity, however, does not extend to global quantities such as the entanglement entropy and Loschmidt echo~\cite{Zabalo2022,Rylands2021Loschmidt,Gaur2022Loschmidt,Gaur2026SFF}.

The three-species problem has an additional internal structure. We label the components red, green, and blue, with $\alpha=R,G,B$ or, equivalently, $\alpha=1,2,3$. The fermions can form pairs in three antisymmetric channels, and unpaired fermions block these channels differently~\cite{he2006superfluidity,chang2006superfluid}. A singly occupied level can still accept a pair of the other two colors. It remains active under pair scattering, and pairing in one channel can change the blocking of another~\cite{Errea2009}. Color-resolved occupations and pairing correlations can thus evolve within a fixed symmetry and local-parity sector.

The model is motivated by multicomponent ultracold gases. Three-component $^6$Li gases become approximately $\mathrm{SU}(3)$-symmetric at high magnetic field, where the three $s$-wave scattering lengths approach a common triplet value~\cite{Williams2009}. We consider equal pairing strengths in the three channels and an identical single-particle spectrum for all three species.

The stationary problem for this Hamiltonian was solved by Errea, Dukelsky, and Ortiz using the rank-three $\mathrm{SO}(6)$ Richardson--Gaudin construction~\cite{Errea2009}. They derived the nested Bethe equations and studied an imbalanced trapped gas with $N_G\geq N_R\geq N_B$. Their phase diagram contains breached-pairing (BP) and unbreached-pairing (UP) regimes, separated by a first-order level crossing between different local-parity sectors. In the imbalanced examples studied there, the dominant pairing channels are green--red and red--blue. Conservation of local level parities prevents the system from following the instantaneous ground state across this crossing.

Here we construct an exact formal solution of the time-dependent Schr\"odinger equation for the inverse-time protocol. We formulate a compatible Gaudin--Knizhnik--Zamolodchikov system~\cite{Knizhnik1984,Yuzbashyan2018} and express its solutions as contour integrals using the Schechtman--Varchenko formalism~\cite{Schechtman1990}. The solution retains the nested root structure of the stationary problem.

Section~\ref{sec:model} introduces the three-species reduced BCS model, its \(\mathfrak{su}(4)\) algebraic realization, and the decomposition into local parity sectors. Section~\ref{sec:stationary-physics} reviews the stationary Richardson--Gaudin construction, while Section~\ref{sec:time-dependent} develops the compatible time-dependent system and constructs the exact wavefunction as a contour integral. Section~\ref{sec:conclusion} summarizes our results. Appendix~\ref{app:root-weights} gives the root and weight conventions, and Appendix~\ref{app:energy} establishes the relation between the
two-site invariants and the physical pairing interaction in the
fermionic realization and derives the scalar energy shift from
the Bethe data. Appendix~\ref{app:current-algebra} derives the current algebra and residue commutativity, while Appendix~\ref{app:off-shell} provides details of the off-shell Bethe vector and the Babujian--Flume construction. Appendix~\ref{app:cycles} discusses the choice of integration paths. Appendix~\ref{app:four-state} presents a four-state sector that appears to be an integrable hyperbolic Landau--Zener model. We calculate its transition probabilities from the strong-coupling ground state. The probabilities for distinct final energies do not depend on the single-particle level spacings, whereas the probabilities for individual states within a degenerate color subspace do. Appendix~\ref{subsec:F-integrability} compares this model with earlier examples~\cite{Sinitsyn2014PRA,Barik2025HLZ} and discusses this dependence.
 Finally, Appendix~\ref{app:rank-one-bcs} shows how the ordinary two-component reduced BCS model is recovered as a special case.

\section{The three-species reduced BCS model}
\label{sec:model}

We consider $L$ single-particle levels with distinct energies $\epsilon_j$, labeled by $j=1,\ldots,L$. Each level contains one spatial orbital and three internal states, labeled by $\alpha=1,2,3$ for red, green, and blue. The operators $c^\dagger_{j\alpha}$ and $c_{j\alpha}$ create and annihilate a fermion of component $\alpha$ on level $j$ and satisfy
\begin{equation}
\{c_{j\alpha},c^\dagger_{k\beta}\}=\delta_{jk}\delta_{\alpha\beta},\qquad \{c_{j\alpha},c_{k\beta}\}=\{c^\dagger_{j\alpha},c^\dagger_{k\beta}\}=0.
\end{equation}
We define
\begin{equation}
n_{j\alpha}=c^\dagger_{j\alpha}c_{j\alpha},\qquad N_j=\sum_{\alpha=1}^{3}n_{j\alpha},\qquad N=\sum_{j=1}^{L}N_j.
\label{eq:model-number}
\end{equation}
Each internal state can be empty or occupied, so the local Fock space has dimension $2^3=8$ and $N_j$ takes the values $0,1,2,3$.

We consider pairs occupying an identical spatial orbital. Their orbital wavefunction is symmetric, so Fermi statistics require the color part to be antisymmetric. For three components, these antisymmetric pair states form an $\overline{\mathbf 3}$ of $\mathrm{SU}(3)$~\cite{he2006superfluidity}. We label each pairing channel by the color absent from the pair. Repeated color indices are summed unless stated otherwise. We define
\begin{equation}
 P^\dagger_{j\alpha} =\frac{1}{2}\epsilon_{\alpha\beta\gamma}
 c^\dagger_{j\beta}c^\dagger_{j\gamma},
 \qquad
 P_{j\alpha}=(P^\dagger_{j\alpha})^\dagger ,
 \label{eq:model-pairs}
\end{equation}
so that
\begin{equation}
 P^\dagger_{j1}=c^\dagger_{j2}c^\dagger_{j3}, \qquad P^\dagger_{j2}=c^\dagger_{j3}c^\dagger_{j1}, \qquad P^\dagger_{j3}=c^\dagger_{j1}c^\dagger_{j2}.
 \label{eq:model-pairs-explicit}
\end{equation}
Here, $P^\dagger_{j1}$ creates a green--blue pair, $P^\dagger_{j2}$ a blue--red pair, and $P^\dagger_{j3}$ a red--green pair. The collective pair operators are
\begin{equation}
 P^\dagger_\alpha=\sum_{j=1}^{L}P^\dagger_{j\alpha},\qquad P_\alpha=(P^\dagger_\alpha)^\dagger =\sum_{j=1}^{L}P_{j\alpha}.
 \label{eq:model-collective-pairs}
\end{equation}

Under a global color rotation $c^\dagger_{j\alpha}\to U_{\alpha\beta}c^\dagger_{j\beta}$ with
$U\in\mathrm{SU}(3)$, the pair-creation operators transform as
\begin{equation}
 P^\dagger_{j\alpha}\longrightarrow (U^*)_{\alpha\beta}P^\dagger_{j\beta}.
 \label{eq:model-pair-antifundamental}
\end{equation}
They form an $\overline{\mathbf 3}$, so the scalar contraction $\sum_{\alpha}P^\dagger_\alpha P_\alpha$ is invariant under global $\mathrm{SU}(3)$ rotations and defines the reduced interaction below.

The Hamiltonian is
\begin{equation}
 H(B)=H_0-g(B)V, \qquad H_0=\sum_{j=1}^{L}\sum_{\alpha=1}^{3} \epsilon_j n_{j\alpha},
 \qquad V=\sum_{\alpha=1}^{3}P^\dagger_\alpha P_\alpha,
 \label{eq:model-hamiltonian}
\end{equation}
with the attractive convention $g(B)=\frac{1}{\nu B}$. We parameterize the interaction strength by $B>0$. In the stationary problem, $B$ is simply a coupling parameter; in the time-dependent problem, it will be identified with the physical time, $B=t$, giving the inverse-time protocol $g(t)=1/(\nu t)$. We take $\nu>0$, so that $g(B)>0$ corresponds to attraction. In terms of the level-resolved pair operators,
\begin{equation}
 V=\sum_{j,k=1}^{L}\sum_{\alpha=1}^{3} P^\dagger_{j\alpha}P_{k\alpha}.
 \label{eq:model-interaction-expanded}
\end{equation}
The terms with $j=k$ are included. They give the local contribution
\begin{equation}
 \sum_{\alpha=1}^{3}P^\dagger_{j\alpha}P_{j\alpha} =n_{j1}n_{j2}+n_{j2}n_{j3}+n_{j3}n_{j1}
 ={N_j\choose2}.
 \label{eq:model-diagonal}
\end{equation}
The corresponding local interaction energies are $0$, $0$, $-g$, and $-3g$ for $N_j=0$, $1$, $2$, and $3$, respectively. The interaction can be written explicitly as
\begin{equation}
\begin{aligned}
 V=\sum_{j,k=1}^{L}\big(c^\dagger_{j2}c^\dagger_{j3}c_{k3}c_{k2} +c^\dagger_{j3}c^\dagger_{j1}c_{k1}c_{k3}+c^\dagger_{j1}c^\dagger_{j2}c_{k2}c_{k1}\big).
\end{aligned}
\label{eq:model-interaction-explicit}
\end{equation}
Thus, the Hamiltonian describes a three-component fermionic gas in which particles occupying one spatial orbital can form pairs in the three antisymmetric color channels (RG), (RB), and (GB), and the interaction term in Eq.~\eqref{eq:model-interaction-explicit} describes the corresponding pair-scattering processes between single-particle levels.

\subsection{Physical symmetry and pairing algebra}
\label{subsec:model-symmetry}

The Hamiltonian has a physical $\mathrm{SU}(3)$ color symmetry together with a $\mathrm{U}(1)$ particle-number symmetry. The $\mathrm{SU}(3)$ transformations describe global rotations among the three colors, while the $\mathrm{U}(1)$ transformations are generated by the conserved total particle number.

The generators of the color rotations are
\begin{equation}
 Q_{\alpha\beta} =\sum_j c^\dagger_{j\alpha}c_{j\beta} -\frac{1}{3}\delta_{\alpha\beta}N.
 \label{eq:model-su3-generators}
\end{equation}
They obey
\begin{equation}
 [Q_{\alpha\beta},Q_{\gamma\delta}] =\delta_{\beta\gamma}Q_{\alpha\delta} -\delta_{\alpha\delta}Q_{\gamma\beta}, \qquad \sum_\alpha Q_{\alpha\alpha}=0.
\end{equation}
The second relation removes the trace and leaves the eight independent generators of $\mathfrak{su}(3)$. The total particle number generates the additional $\mathfrak{u}(1)$ transformation.

The pair-creation operators transform in the conjugate antifundamental representation,
\begin{equation}
 [Q_{\mu\nu},P^\dagger_{j\alpha}] =-\delta_{\mu\alpha}P^\dagger_{j\nu} +\frac{1}{3}\delta_{\mu\nu}P^\dagger_{j\alpha}.
 \label{eq:model-pair-transformation}
\end{equation}
Consequently, the interaction is an $\mathrm{SU}(3)$ scalar, and
\begin{equation}
 [Q_{\mu\nu},V]=0, \qquad [Q_{\mu\nu},H(B)]=0, \qquad [N,H(B)]=0.
 \label{eq:model-symmetry}
\end{equation}

At the level of Lie algebras, the physical symmetry of the Hamiltonian is $\mathfrak{su}(3)\oplus\mathfrak{u}(1)$. The Hamiltonian contains the number-conserving combinations $P^\dagger_\alpha P_\alpha$, but not all particle--hole operators separately. Nevertheless, the pair operators and the particle--hole bilinears close under commutation. In particular, $[P_\alpha,P^\dagger_\beta]=K_{\alpha\beta}$ for $\alpha\ne\beta$, so the off-diagonal particle--hole operators are generated by the pairing operators. The resulting fifteen operators form the minimal closed dynamical algebra $\mathfrak{so}(6,\mathbb C)\simeq\mathfrak{sl}(4,\mathbb C)$, whose compact real form is $\mathfrak{su}(4)$. Thus, $\mathfrak{su}(4)$ describes the closed algebra generated by the Hamiltonian's building blocks, rather than an additional physical symmetry of the Hamiltonian.

In the remainder of this subsection, the level index is suppressed. Thus, $c_\alpha\equiv c_{j\alpha}$, $P_\alpha\equiv P_{j\alpha}$, and $n_\alpha\equiv n_{j\alpha}$ refer to one fixed level. We introduce
\begin{equation}
 K_{\alpha\beta} =c^\dagger_\alpha c_\beta -\frac12\delta_{\alpha\beta}, \qquad \alpha,\beta=1,2,3.
 \label{eq:model-shifted-ph}
\end{equation}

The nine operators $K_{\alpha\beta}$ together with the three pair creators and three pair annihilators give the fifteen generators
\begin{equation}
 \left\{ K_{11},K_{22},K_{33}, K_{12},K_{13},K_{21},K_{23},K_{31},K_{32},
 P^\dagger_1,P^\dagger_2,P^\dagger_3, P_1,P_2,P_3 \right\}.
 \label{eq:model-fifteen-generators}
\end{equation}
The particle--hole generators satisfy
\begin{equation}
 [K_{\alpha\beta},K_{\gamma\delta}] =\delta_{\beta\gamma}K_{\alpha\delta} -\delta_{\alpha\delta}K_{\gamma\beta}.
 \label{eq:model-KK-commutator}
\end{equation}
Their commutators with the pair operators are
\begin{equation}
 [K_{\mu\nu},P^\dagger_\alpha] =-\delta_{\mu\alpha}P^\dagger_\nu +\delta_{\mu\nu}P^\dagger_\alpha, \qquad [K_{\mu\nu},P_\alpha] =\delta_{\nu\alpha}P_\mu -\delta_{\mu\nu}P_\alpha.
 \label{eq:model-KP-commutators}
\end{equation}
The pair creators commute among themselves, as do the pair annihilators,
\begin{equation}
 [P^\dagger_\alpha,P^\dagger_\beta]=0, \qquad [P_\alpha,P_\beta]=0.
 \label{eq:model-pair-pair-commutators}
\end{equation}
The mixed pair commutators are
\begin{equation}
 [P_\alpha,P^\dagger_\beta] =c^\dagger_\alpha c_\beta =K_{\alpha\beta}, \qquad \alpha\ne\beta,
 \label{eq:model-mixed-pair-commutator}
\end{equation}
and
\begin{equation}
 [P_\alpha,P^\dagger_\alpha] =1-n_\beta-n_\gamma =-K_{\beta\beta}-K_{\gamma\gamma},
 \qquad \{\alpha,\beta,\gamma\}=\{1,2,3\}.
 \label{eq:model-diagonal-pair-commutator}
\end{equation}
All commutators remain within the fifteen-dimensional complexified Lie algebra,
\begin{equation}
 \mathfrak{so}(6,\mathbb C)\simeq\mathfrak{sl}(4,\mathbb C).
 \label{eq:model-so6-su4}
\end{equation}
Its compact real form satisfies $ \mathfrak{so}(6)\simeq\mathfrak{su}(4)$. This is the algebraic structure underlying the Richardson--Gaudin construction. It contains the complexification of the physical $\mathfrak{su}(3)\oplus\mathfrak{u}(1)$ algebra, but is larger because it also contains the pair operators that connect sectors with different particle numbers.

The algebra can also be seen directly from a Majorana representation. Three complex fermion modes give six Majorana operators,
\begin{equation}
 \gamma_{2\alpha-1}=c_\alpha+c^\dagger_\alpha, \qquad \gamma_{2\alpha}=-i(c_\alpha-c^\dagger_\alpha), \qquad \alpha=1,2,3,
 \label{eq:model-majorana-definition}
\end{equation}
with $ \{\gamma_a,\gamma_b\}=2\delta_{ab}$. The fifteen Hermitian bilinears
\begin{equation}
 M_{ab}=\frac{i}{2}\gamma_a\gamma_b, \qquad 1\leq a<b\leq6,
 \label{eq:model-so6-bilinears}
\end{equation}
provide the standard fermionic realization of the compact algebra $\mathfrak{so}(6)$ (with Hermitian-generator convention). Their complex span gives $\mathfrak{so}(6,\mathbb C)$, while the operators in Eq.~\eqref{eq:model-fifteen-generators} provide another basis for this complexified algebra. The isomorphism $\mathfrak{so}(6,\mathbb C)\simeq\mathfrak{sl}(4,\mathbb C)$ is the Lie-algebra isomorphism $D_3\simeq A_3$.

\subsection{The $\mathfrak{su}(4)$ realization}
\label{subsec:model-su4-realization}

The fermionic realization corresponds to the compact real form $\mathfrak{su}(4)$. For the Gaudin construction, we use its complexification $\mathfrak{sl}(4,\mathbb C)$. We introduce an auxiliary index $0$ together with the three physical color indices $\alpha=1,2,3$. On level $j$, define
\begin{equation}
\begin{aligned}
 E^{(j)}_{00} &= -\frac12N_j+\frac34\id, & E^{(j)}_{\alpha0} &= P^\dagger_{j\alpha}, \\
 E^{(j)}_{0\alpha} &= P_{j\alpha},& E^{(j)}_{\alpha\beta} &= -c^\dagger_{j\beta}c_{j\alpha} +\delta_{\alpha\beta} \left(\frac12N_j-\frac14\id\right).
\end{aligned}
\label{eq:model-su4-map}
\end{equation}

The nine operators $E^{(j)}_{\alpha\beta}$ contain the particle--hole sector. The six operators $E^{(j)}_{\alpha0}$ and $E^{(j)}_{0\alpha}$ are the pair creation and annihilation operators. Notice that the color indices are transposed relative to the shifted particle--hole operators introduced above:
\begin{equation}
 E^{(j)}_{\alpha\beta} = -K^{(j)}_{\beta\alpha} -\delta_{\alpha\beta}E^{(j)}_{00}.
\label{eq:model-E-K-transpose}
\end{equation}
This transposition produces the conjugation convention for the color Dynkin labels used in Sec.~\ref{subsec:stationary-roots} and Appendix~\ref{app:root-weights}.

Conversely, the original pairing generators are recovered from the matrix units as
\begin{equation}
 P^\dagger_{j\alpha}=E^{(j)}_{\alpha0}, \qquad P_{j\alpha}=E^{(j)}_{0\alpha}, \qquad K^{(j)}_{\alpha\beta} = -E^{(j)}_{\beta\alpha} -\delta_{\alpha\beta}E^{(j)}_{00}.
\label{eq:model-su4-inverse-map}
\end{equation}
The two descriptions are related by an invertible change of operator basis.

The diagonal operators obey $ \sum_{a=0}^{3}E^{(j)}_{aa}=0$, so the sixteen operators $E^{(j)}_{ab}$ are subject to one linear relation and span a fifteen-dimensional algebra. A direct calculation gives
\begin{equation}
 [E^{(j)}_{ab},E^{(k)}_{cd}] = \delta_{jk} \left( \delta_{bc}E^{(j)}_{ad} - \delta_{ad}E^{(j)}_{cb} \right).
\label{eq:model-gl4}
\end{equation}
These are the matrix-unit commutation relations of $\mathfrak{sl}(4,\mathbb C)$. The relation
\begin{equation}
 \left(E^{(j)}_{ab}\right)^\dagger = E^{(j)}_{ba}
\end{equation}
holds in the fermionic representation. Hence, for $a<b$, the anti-Hermitian combinations
\begin{equation}
 E^{(j)}_{ab}-E^{(j)}_{ba}, \qquad i\left(E^{(j)}_{ab}+E^{(j)}_{ba}\right),
\end{equation}
together with three independent traceless anti-Hermitian diagonal combinations, span the compact real form $\mathfrak{su}(4)$. 

Every $E^{(j)}_{ab}$ is even under fermion parity. Operators at different levels commute as ordinary operators, and no Jordan--Wigner strings are required. The physical color generators are contained in the $3\times3$ color block. Using Eq.~\eqref{eq:model-E-K-transpose}, they can be written as
\begin{equation}
 Q_{\alpha\beta} = \sum_j c^\dagger_{j\alpha}c_{j\beta} -\frac13\delta_{\alpha\beta}N = -\sum_j E^{(j)}_{\beta\alpha} +\delta_{\alpha\beta} \left( \frac{N}{6}-\frac{L}{4}\id \right).
\label{eq:model-su3-inside-su4}
\end{equation}
The remaining diagonal direction is generated locally by
\begin{equation}
 h_j = N_j-\frac32\id = -2E^{(j)}_{00}.
\label{eq:model-local-h}
\end{equation}
The pair generators satisfy
\begin{equation}
 [h_j,E^{(j)}_{\alpha0}] =2E^{(j)}_{\alpha0}, \qquad [h_j,E^{(j)}_{0\alpha}] =-2E^{(j)}_{0\alpha}.
 \label{eq:model-pair-u1-charges}
\end{equation}
Thus $E^{(j)}_{\alpha0}=P^\dagger_{j\alpha}$ carries charge $+2$ under the particle-number $\mathrm{U}(1)$, while $E^{(j)}_{0\alpha}=P_{j\alpha}$ carries charge $-2$. They create and annihilate a pair, respectively, and change the local particle number by $+2$ and $-2$.

\subsection{Local representations and parity sectors}
\label{subsec:model-parity}

The one-body part preserves every $N_j$. For $j\ne k$, an interaction term $P^\dagger_{j\alpha}P_{k\alpha}$ removes a pair from level $k$ and adds it to level $j$, whereas the terms with $j=k$ leave the level occupation unchanged. Thus, the occupation of any individual level can change only by $0$, $+2$, or $-2$. Hence, the local fermion parity $ \Pi_j=(-1)^{N_j}$ is conserved,
\begin{equation}
 [\Pi_j,H(B)] = [(-1)^{N_j},H(B)] = 0 .
 \label{eq:model-parity}
\end{equation}
This holds for every value of the coupling, and for any time dependence of $g$.

The local Fock space has dimension $2^3=8$, since each color can be either empty or occupied. The even-parity states have $N_j=0$ or $N_j=2$, while the odd-parity states have $N_j=1$ or $N_j=3$. Thus,
\begin{equation}
 \mathcal H_j = \mathcal H_j^{\rm even} \oplus \mathcal H_j^{\rm odd}.
 \label{eq:model-local-parity-decomposition}
\end{equation}

The even sector consists of the empty state and the three possible two-component pair states,
\begin{equation}
 \mathcal H_j^{\rm even} = \operatorname{span} \left\{ |0\rangle_j, P^\dagger_{j1}|0\rangle_j, P^\dagger_{j2}|0\rangle_j, P^\dagger_{j3}|0\rangle_j \right\}.
 \label{eq:model-even-module}
\end{equation}
It is four-dimensional. The odd sector consists of the three singly occupied states and the fully occupied state,
\begin{equation}
 \mathcal H_j^{\rm odd} = \operatorname{span} \left\{ c^\dagger_{j1}|0\rangle_j, c^\dagger_{j2}|0\rangle_j,
 c^\dagger_{j3}|0\rangle_j, |123\rangle_j \right\},
 \label{eq:model-odd-module}
\end{equation}
where
\begin{equation}
 |123\rangle_j = c^\dagger_{j1}c^\dagger_{j2}c^\dagger_{j3}|0\rangle_j .
 \label{eq:model-filled-state}
\end{equation}
This sector is also four-dimensional.

With the local generators defined above, the even sector realizes the fundamental representation $\mathbf4$, while the odd sector realizes the antifundamental representation $\overline{\mathbf4}$. Thus, the local representation type is fixed by the conserved parity and cannot change during the evolution.

Let $\mathcal J_e$ and $\mathcal J_o$ denote the sets of even and odd levels, respectively. They form a partition of the set of all levels, $ \mathcal J_e\sqcup\mathcal J_o = \{1,\ldots,L\}$, and we write
\begin{equation}
 L_e=|\mathcal J_e|, \qquad L_o=|\mathcal J_o|, \qquad L_e+L_o=L .
 \label{eq:model-parity-counts}
\end{equation}

For a fixed assignment $(\mathcal J_e,\mathcal J_o)$, the corresponding many-body representation space is
\begin{equation}
 \mathcal H_{\mathcal J_e,\mathcal J_o} = \bigotimes_{j\in\mathcal J_e}\mathcal H_j^{\rm even} \otimes
 \bigotimes_{j\in\mathcal J_o}\mathcal H_j^{\rm odd}.
 \label{eq:model-fixed-parity-space}
\end{equation}
The complete Hilbert space is the direct sum over all such assignments,
\begin{equation}
 \mathcal H = \bigoplus_{\mathcal J_e\sqcup\mathcal J_o=\{1,\ldots,L\}} \mathcal H_{\mathcal J_e,\mathcal J_o}.
 \label{eq:model-parity-decomposition}
\end{equation}
There are $2^L$ possible assignments of local parities. Once an initial parity sector is chosen, the sets $\mathcal J_e$ and $\mathcal J_o$ are fixed and remain unchanged under the dynamics. All subsequent constructions are performed inside one fixed space $\mathcal H_{\mathcal J_e,\mathcal J_o}$. If the initial state is a superposition of different parity sectors, it is first decomposed into those sectors. Each component then evolves independently.

The odd sector has a simple Pauli-blocking interpretation. Consider a level containing one fermion of color $1$,
\begin{equation}
 |1\rangle_j = c^\dagger_{j1}|0\rangle_j .
 \label{eq:model-blocked-state}
\end{equation}
A second fermion of that color cannot be created on that level because $ \left(c^\dagger_{j1}\right)^2=0$. The level can nevertheless accept a pair made from the other two colors. Using Eq.~\eqref{eq:model-pairs-explicit}, one obtains
\begin{equation}
 P^\dagger_{j1}|1\rangle_j = c^\dagger_{j2}c^\dagger_{j3}c^\dagger_{j1}|0\rangle_j \ne 0 ,
 \label{eq:model-allowed-blocked-pair}
\end{equation}
whereas
\begin{equation}
 P^\dagger_{j2}|1\rangle_j = c^\dagger_{j3}c^\dagger_{j1}c^\dagger_{j1}|0\rangle_j = 0 ,
 \label{eq:model-blocked-pair-two}
\end{equation}
and
\begin{equation}
 P^\dagger_{j3}|1\rangle_j = c^\dagger_{j1}c^\dagger_{j2}c^\dagger_{j1}|0\rangle_j = 0 .
 \label{eq:model-blocked-pair-three}
\end{equation}
Thus, the color-$1$ fermion blocks the pair channels $P^\dagger_{j2}$ and $P^\dagger_{j3}$, but not the channel $P^\dagger_{j1}$. The nonvanishing action produces the fully occupied state. Its positive sign is fixed by the ordering convention,
\begin{equation}
 P^\dagger_{j1}|1\rangle_j = |123\rangle_j .
 \label{eq:model-blocked-to-filled}
\end{equation}

The word ``blocked'' does not mean that an odd level is completely inactive. It means that the unpaired fermion prevents pair creation in the channels that would require a second fermion of that color. The allowed and forbidden channels depend on the unpaired fermion's color. Since even and odd levels carry different local $\mathfrak{su}(4)$
representations, they couple differently to the simple-root directions of $\mathfrak{sl}(4,\mathbb C)$, and the blocking rule determines how the two representations enter the nested Bethe equations of Sec.~\ref{subsec:stationary-roots}.

\subsection{The Lax operator and the commuting charges}
\label{subsec:model-lax}

The local $\mathfrak{su}(4)$ generators can be assembled into a rational Gaudin Lax operator. The spectral parameter $u$ resolves the single-particle levels, while a constant Cartan twist introduces the particle-number direction. This gives the rational Richardson--Gaudin realization of the model~\cite{Gaudin1976,Dukelsky2004}.

Let $\mathrm e_{ab}$ denote the standard matrix units in an auxiliary four-dimensional space,
\begin{equation}
 (\mathrm e_{ab})_{cd} = \delta_{ac}\delta_{bd}, \qquad a,b,c,d=0,1,2,3.
 \label{eq:model-auxiliary-matrix-units}
\end{equation}
In particular, $\mathrm e_{00}$ projects onto the auxiliary basis direction labeled by $0$. Define
\begin{equation}
 \mathcal L_{ab}(u;B) = A_{ab}(B) + \sum_{j=1}^{L} \frac{E^{(j)}_{ab}}{u-\epsilon_j},
 \qquad A(B) = 2\nu B \left( \mathrm e_{00}-\frac14\mathbf 1_4 \right),
 \label{eq:model-lax}
\end{equation}
where $a,b=0,1,2,3$. The matrix $A(B)$ is traceless and distinguishes the auxiliary direction from the three color directions. It acts only in the auxiliary space, while the $E^{(j)}_{ab}$ act on the fermionic Hilbert space of level $j$.

The contribution of the twist to the residue at level $j$ is
\begin{equation}
 \operatorname{Tr}_{\rm aux} \left[ A(B)E^{(j)} \right] = \sum_{a,b=0}^3 A_{ab} E^{(j)}_{ba} = 2\nu B E^{(j)}_{00}.
 \label{eq:model-twist-residue}
\end{equation}
Here, the trace is over the auxiliary indices, and the tracelessness relation has been used. Since $E^{(j)}_{00}$ is invariant under global color rotations,
\begin{equation}
 \left[ Q_{\alpha\beta}, \operatorname{Tr}_{\rm aux} \left[ A(B)E^{(j)} \right] \right] = 0,
 \label{eq:model-twist-color-invariance}
\end{equation}
the twist preserves the physical $\mathrm{SU}(3)$ symmetry.

It is useful to separate the twist from the operator-valued rational current,
\begin{equation}
 \mathcal J_{ab}(u) = \sum_{j=1}^{L} \frac{E^{(j)}_{ab}}{u-\epsilon_j}, \qquad \mathcal L_{ab}(u;B) = A_{ab}(B)+\mathcal J_{ab}(u).
 \label{eq:model-rational-current}
\end{equation}
The current components connecting the auxiliary direction $0$ with the color directions are the pair currents,
\begin{equation}
 \mathcal J_{\alpha0}(u) = \sum_{j=1}^{L} \frac{P^\dagger_{j\alpha}}{u-\epsilon_j}, \qquad \mathcal J_{0\alpha}(u) =
 \sum_{j=1}^{L} \frac{P_{j\alpha}}{u-\epsilon_j}.
 \label{eq:model-pair-currents}
\end{equation}

Using the local matrix-unit algebra and the fact that operators on different levels commute, the rational currents satisfy
\begin{align}
 [\mathcal J_{ab}(u),\mathcal J_{cd}(v)] = -\frac{1}{u-v} \Big[ \delta_{bc} \big( \mathcal J_{ad}(u)-\mathcal J_{ad}(v)
 \big) - \delta_{ad} \big( \mathcal J_{cb}(u)-\mathcal J_{cb}(v) \big) \Big].
 \label{eq:model-current-algebra}
\end{align}
A derivation is given in Appendix~\ref{app:current-algebra}. Notice that the twist $A(B)$ is not part of this untwisted current algebra. It enters the quadratic generating function and produces the Cartan term in the residues.

The quadratic invariant of the Lax matrix is
\begin{equation}
 \tau_2(u;B) = \frac12\operatorname{Tr}_{\rm aux}\mathcal L(u;B)^2 = \frac12 \sum_{a,b=0}^{3} \mathcal L_{ab}(u;B)\mathcal L_{ba}(u;B).
 \label{eq:model-tau2}
\end{equation}
Introduce the two-site invariant
\begin{equation}
 \Omega_{jk} = \sum_{a,b=0}^{3} E^{(j)}_{ab}E^{(k)}_{ba}.
 \label{eq:model-omega-lax}
\end{equation}

For distinct levels $j\ne k$, the fermionic realization of $\Omega_{jk}$
naturally separates into three contributions. The components connecting
the auxiliary index $0$ with a color index describe pair transfer,
\[
  \sum_{\alpha=1}^{3}
  \big(P^\dagger_{j\alpha}P_{k\alpha}
      +P^\dagger_{k\alpha}P_{j\alpha}\big),
\]
in which a pair moves between levels $j$ and $k$ without changing its
color composition. The remaining contributions arise from the color
particle--hole block and the diagonal term
$E^{(j)}_{00}E^{(k)}_{00}$, which depends only on the occupations of
the two levels. The explicit fermionic expressions for these
contributions are derived in Appendix~\ref{subsec:app-omega}.

The two-site invariant is invariant under simultaneous $\mathfrak{sl}(4,\mathbb C)$ transformations on the two levels,
\begin{equation}
 \left[ E^{(j)}_{ab}+E^{(k)}_{ab}, \Omega_{jk} \right] = 0.
 \label{eq:model-diagonal-invariance}
\end{equation}
As shown in Appendix~\ref{subsec:app-omega}, the local quadratic
Casimir takes the same value, $\Omega_{jj}=\frac{15}{4}\id$,
throughout the local Fock space. In particular, this value is
independent of whether the local representation is fundamental
or antifundamental.

Expanding the quadratic invariant gives
\begin{equation}
 \tau_2(u;B) = \frac12\operatorname{Tr}_{\rm aux}A(B)^2 + \frac{15}{8} \sum_{j=1}^{L} \frac{1}{(u-\epsilon_j)^2}
 + \sum_{j=1}^{L} \frac{\mathcal R_j(B)}{u-\epsilon_j},
 \label{eq:model-tau-expansion}
\end{equation}
where, using Eq.~\eqref{eq:model-twist-residue},
\begin{equation}
 \mathcal R_j(B) = \operatorname*{Res}_{u=\epsilon_j}\tau_2(u;B) = 2\nu B E^{(j)}_{00} + \sum_{k\ne j} \frac{\Omega_{jk}}{\epsilon_j-\epsilon_k}.
 \label{eq:model-residue}
\end{equation}
The double-pole coefficient is scalar because the fundamental and antifundamental local representations have an identical quadratic Casimir. The $u$-independent term $\frac12\operatorname{Tr}_{\rm aux}A(B)^2$ does not contribute to the residues.

The residues commute~\cite{Gaudin1976,Dukelsky2004},
\begin{equation}
 [\mathcal R_i(B),\mathcal R_j(B)]=0,
 \label{eq:model-residue-commutativity}
\end{equation}
and equivalently the quadratic generating functions commute,
\begin{equation}
 [\tau_2(u;B),\tau_2(v;B)]=0.
 \label{eq:model-tau-commutativity}
\end{equation}
The first relation follows from the rational current algebra and Eq.~\eqref{eq:model-diagonal-invariance}. The second follows because the remaining double-pole terms are scalar. Thus, the quadratic generating function encodes the mutually commuting residues.

The quadratic residues are sufficient to reconstruct the Hamiltonian considered here, but they do not exhaust the commuting structure of the rank-three Gaudin model. For $\mathfrak{sl}(4,\mathbb C)$, independent invariants occur at degrees two, three, and four, and the cubic and quartic invariants generate additional commuting operators~\cite{LermaErrea2007}. These additional operators are not required to reconstruct the present Hamiltonian, although they can further distinguish states in sectors where the quadratic charges alone leave degeneracies. As shown below, the reduced BCS Hamiltonian can be expressed in terms of the quadratic Gaudin charges together with the conserved particle number and the global $\mathrm{SU}(3)$ Casimir.

Define the normalized Gaudin charges by
\begin{equation}
 R_j(B) = -\frac1\nu\mathcal R_j(B) = Bh_j - \frac1\nu \sum_{k\ne j} \frac{\Omega_{jk}}{\epsilon_j-\epsilon_k}, \qquad [R_i(B),R_j(B)]=0,
 \label{eq:model-gaudin-charges}
\end{equation}
with $h_j$ as in Eq.~\eqref{eq:model-local-h}. The coefficient $2\nu B$ in the twist is fixed so that the first term in Eq.~\eqref{eq:model-gaudin-charges} is $Bh_j$.

Multiplying Eq.~\eqref{eq:model-gaudin-charges} by $\epsilon_j$ and summing over the levels gives
\begin{equation}
 \sum_{j=1}^{L}\epsilon_jR_j(B) = B\sum_{j=1}^{L}\epsilon_jh_j - \frac{1}{2\nu} \sum_{j\ne k}\Omega_{jk}.
 \label{eq:model-weighted-charges}
\end{equation}
The ordered terms are paired using
\begin{equation}
 \frac{\epsilon_j}{\epsilon_j-\epsilon_k} + \frac{\epsilon_k}{\epsilon_k-\epsilon_j} = 1.
 \label{eq:model-weighted-denominator-identity}
\end{equation}

The sum of two-site invariants in Eq.~\eqref{eq:model-weighted-charges} is related to the physical interaction. To show it we introduce the global generators
\begin{equation}
 \mathcal E_{ab} = \sum_{j=1}^{L}E^{(j)}_{ab}.
 \label{eq:model-global-generators}
\end{equation}
The global $\mathfrak{su}(4)$ quadratic Casimir in the present normalization is
\begin{equation}
 C_2^{\mathfrak{su}(4)} = \sum_{a,b=0}^{3} \mathcal E_{ab}\mathcal E_{ba} = \sum_{j,k=1}^{L}\Omega_{jk}.
 \label{eq:model-global-su4-casimir}
\end{equation}
Separating the local contributions, $\Omega_{jj}=\tfrac{15}{4}\id$, gives
\begin{equation}
 \sum_{j\ne k}\Omega_{jk} = C_2^{\mathfrak{su}(4)}-\frac{15L}{4}\id.
 \label{eq:model-global-casimir-split}
\end{equation}
Evaluating the sum in the fermionic realization, as detailed in
Appendix~\ref{subsec:app-omega}, we obtain the operator identity
\begin{equation}
 \sum_{j\ne k}\Omega_{jk} = 2V+C_{\rm op},
 \label{eq:model-omega-identity}
\end{equation}
where
\begin{equation}
 C_{\rm op} = C_2^{\mathrm{SU}(3)} + \frac{(2N-3L)^2}{12} - 2N - \frac{3L}{4}
 \label{eq:model-Cop}
\end{equation}
and
\begin{equation}
 C_2^{\mathrm{SU}(3)} = \sum_{\alpha,\beta=1}^{3} Q_{\alpha\beta}Q_{\beta\alpha}.
 \label{eq:model-su3-casimir}
\end{equation}
The key feature of this identity is the cancellation of all
dependence on individual level occupations. In particular, the
diagonal contributions $\binom{N_j}{2}$ to the pairing interaction
$V$, Eq.~\eqref{eq:model-diagonal}, cancel against the corresponding
terms arising from the color particle--hole block, while the
remaining terms quadratic in $N_j$ cancel among themselves. As a
result, the difference between $\sum_{j\ne k}\Omega_{jk}$ and $2V$
is expressed entirely in terms of the total particle number and the
global $\mathrm{SU}(3)$ Casimir.

For an $\mathrm{SU}(3)$ irrep with Dynkin labels $(p,q)$,
\begin{equation}
 C_2^{\mathrm{SU}(3)}(p,q) = \frac23 \left( p^2+q^2+pq+3p+3q \right).
 \label{eq:model-su3-casimir-eigenvalue}
\end{equation}
The labels $(p,q)$ identify the representation. In particular, $(0,0)$ is the singlet $\mathbf{1}$, $(1,0)$ is the fundamental $\mathbf{3}$, $(0,1)$ is the antifundamental $\overline{\mathbf{3}}$, and
$(1,1)$ is the adjoint $\mathbf{8}$. Their Casimir eigenvalues are
\begin{equation}
 C_2^{\mathrm{SU}(3)}(0,0)=0, \qquad C_2^{\mathrm{SU}(3)}(1,0) = C_2^{\mathrm{SU}(3)}(0,1) =\frac83,
 \qquad C_2^{\mathrm{SU}(3)}(1,1)=6.
 \label{eq:model-su3-casimir-values}
\end{equation}

The global Casimir commutes with all global $\mathfrak{su}(4)$ generators, but the interaction $V$ does not. In particular, the pair generators do not commute with $V$. Equation~\eqref{eq:model-omega-identity} relates the physical interaction to the larger algebraic invariant without implying a full $\mathfrak{su}(4)$ symmetry of the Hamiltonian.

To recover the physical Hamiltonian from the Gaudin charges, we now restrict to a sector with fixed total particle number $N$ and fixed global color irrep $\lambda$. Writing $\lambda=(p,q)$ in the physical color convention, the operator $C_{\rm op}$ becomes the scalar $2D_{N,\lambda}$, where
\begin{equation}
 D_{N,\lambda} = \frac12C_2^{\mathrm{SU}(3)}(\lambda) + \frac16 \left( N-\frac32L \right)^2 - N - \frac{3L}{8}.
 \label{eq:model-D-sector}
\end{equation}
Using $N_j=h_j+\frac32\id$, the physical Hamiltonian~\eqref{eq:model-hamiltonian} can be written as
\begin{equation}
 H(B) = \frac1B \sum_{j=1}^{L}\epsilon_jR_j(B) + \left( \frac32\sum_{j=1}^{L}\epsilon_j + \frac{D_{N,\lambda}}{\nu B} \right)\id .
 \label{eq:model-H-from-charges}
\end{equation}

Thus, within each fixed $(N,\lambda)$ sector, the physical Hamiltonian \eqref{eq:model-hamiltonian} is obtained from the commuting Richardson--Gaudin charges by a scalar shift. The shift depends only on the total particle number and the global $\mathrm{SU}(3)$ Casimir. The charges $R_j(B)$ can be used to diagonalize the physical Hamiltonian in each such sector.

\section{Stationary setup}
\label{sec:stationary-physics}

We shall now examine the model at fixed $B$, or equivalently at fixed coupling $g=1/(\nu B)$. The stationary Richardson--Gaudin solution was obtained by Errea, Dukelsky, and Ortiz using the rank-three $\mathrm{SO}(6)$ construction~\cite{Errea2009}. We use the equivalent $\mathfrak{su}(4)$ realization of Sec.~\ref{subsec:model-su4-realization}. By Eq.~\eqref{eq:model-so6-su4}, the two formulations describe an identical integrable stationary problem. It does not follow that the roots carry identical labels. The choice of Cartan generators and simple roots is different, and the roots must be transformed together with the generators and the weights. At the Lie-algebra level, the physical
$\mathfrak{su}(3)\oplus\mathfrak{u}(1)$ symmetry is embedded in the integrability algebra as described in Eqs.~\eqref{eq:model-su3-inside-su4} and \eqref{eq:model-local-h}. The color $\mathfrak{su}(3)$ supplies two Cartan directions, while the
third is represented locally by $h_j=N_j-\frac32\id$ and globally by $\sum_j h_j=N-\frac32L\id$.

The stationary equations will be used here to identify the sectors and the initial states for the time-dependent problem. We express the stationary solution in the equivalent $\mathfrak{su}(4)$ formulation introduced in Sec.~\ref{subsec:model-su4-realization}, rather than the $\mathfrak{so}(6)$ language used in Ref.~\cite{Errea2009}. The phase diagram itself, including the breached-pairing and unbreached-pairing regimes, is taken from Ref.~\cite{Errea2009} and is not reanalyzed. The BP and UP ground states are labeled there by different sets of level seniorities $\sigma_j$, with $\sigma_j=0$ and $\sigma_j=1$ corresponding respectively to even and odd occupation of level $j$. The two states have different local-parity patterns. Since the pairing Hamiltonian preserves $\Pi_j=(-1)^{N_j}$ on every level, they belong to dynamically disconnected sectors. Consequently, varying the pairing strength cannot cause the system to follow the instantaneous ground state across the BP--UP level crossing. The representation and energy bookkeeping in the present $\mathfrak{su}(4)$ convention are collected in Appendices~\ref{app:root-weights} and~\ref{app:energy}.

\subsection{Static Bethe-root structure}
\label{subsec:stationary-roots}

At fixed coupling, the color-highest-weight eigenstates are obtained from the rank-three Gaudin problem in the local $\mathfrak{su}(4)$ representations. The remaining states in the corresponding $\mathrm{SU}(3)$ multiplet are generated by the global color-lowering operators.

The construction is nested and contains three families of spectral parameters. Those of Errea, Dukelsky, and Ortiz are adapted to $\mathrm{SO}(6)$, whereas we use the simple roots $\alpha_1,\alpha_2,\alpha_3$ of the $A_3$ system listed in Appendix~\ref{app:root-weights}. We do not identify the two sets of labels term by term. We denote the roots in the present basis by
\begin{equation}
 \{w_a\}_{a=1}^{N_w}, \qquad \{u_b\}_{b=1}^{N_u}, \qquad \{v_c\}_{c=1}^{N_v}, \qquad
 N_{\rm root}=N_w+N_u+N_v.
 \label{eq:stationary-root-families}
\end{equation}
The three families of Bethe roots have distinct physical roles, set by
the simple-root lowering operators of Eq.~\eqref{eq:app-lowering-generators}. The first-level roots $w$
are associated with $f_1=E_{10}=P_1^\dagger=c_2^\dagger c_3^\dagger$, which
creates a pair and raises the particle number by two. The roots $u$ and $v$
are associated with $f_2\propto c_1^\dagger c_2$ and $f_3\propto c_2^\dagger c_3$,
which change the color of a fermion but conserve the particle number. Hence
$N_w$ counts the pairs added to the highest-weight reference state, irrespective
of their color composition, as in Eq.~\eqref{eq:stationary-first-root-count}, while $N_u$ and $N_v$ fix the color
weight and, through Eq.~\eqref{eq:stationary-root-counting}, the labels $(p,q)$. Although $f_1$ creates only
green--blue pairs, the subsequent color rotations generated by $f_2$ and $f_3$
produce pairs in all three channels and also re-color the unpaired fermions on
odd levels.

In the stationary problem, the roots are determined by the Bethe equations, which are obtained by setting the derivatives of the Yang--Yang function with respect to the roots to zero. The construction of Sec.~\ref{sec:time-dependent} uses these variables as integration variables.

The diagonal twist $A(B)$ in Eq.~\eqref{eq:model-lax} enters the Bethe
equations through its associated weight $\theta$. The trace form
$\mathrm{Tr}(XY)$ identifies a traceless diagonal matrix
$\mathrm{diag}(H_0,\dots,H_3)$ with the weight $\sum_a H_a \mathbf e_a$,
such that $(\alpha,\theta)=\alpha\big(A(B)\big)$ for any root $\alpha$.
Writing $A(B)=-\nu B\,h$, where
$h=-2\big(\mathrm e_{00}-\tfrac14\mathbf 1_4\big)$ is the Cartan element
whose representation on level $j$ is given by $h_j$ in
Eq.~\eqref{eq:model-local-h}, we obtain
$\theta=2\nu B\big(\mathbf e_0-\tfrac14\sum_{a=0}^{3}\mathbf e_a\big).
$\footnote{Equivalently, $\theta=2\nu B\,\varpi^{[1]}$, with $\varpi^{[1]}$ the fundamental weight defined in Appendix~\ref{app:root-weights}.}
Its pairings with the simple roots are therefore
\begin{equation}
  (\alpha_r,\theta)=-\nu B\,\alpha_r(h), \qquad
  (\alpha_1,\theta)=2\nu B, \qquad
  (\alpha_2,\theta)=(\alpha_3,\theta)=0.
  \label{eq:stationary-twist-pairings}
\end{equation}
Here $\alpha_r(h)$ is defined through the lowering operators of
Eq.~\eqref{eq:app-lowering-generators}, $[h,f_r]=-\alpha_r(h)f_r$, which gives $\alpha_1(h)=-2$ and
$\alpha_2(h)=\alpha_3(h)=0$. This has a direct physical interpretation:
$f_1=P_1^\dagger$ increases the particle number by two, whereas $f_2$ and
$f_3$ redistribute fermions among the three colors without changing the
total particle number. Since the twist couples to the particle number
rather than to the color degrees of freedom, it appears explicitly only
in the first-level ($w$-root) Bethe equation.

Labeling all roots collectively as $t_1,\ldots,t_{N_{\rm root}}$, with
$c(\ell)\in\{1,2,3\}$ the family of $t_\ell$, these Bethe equations take the
Lie-algebraic form
\begin{equation}
 (\alpha_{c(\ell)},\theta) + \sum_{j=1}^{L} \frac{(\alpha_{c(\ell)},\Lambda_j)} {t_\ell-\epsilon_j} - \sum_{m\ne\ell} \frac{(\alpha_{c(\ell)},\alpha_{c(m)})} {t_\ell-t_m} = 0.
 \label{eq:stationary-abstract-bethe}
\end{equation}

The highest weight associated with level $j$ is
\begin{equation}
 \Lambda_j =
 \begin{cases}
 \varpi^{[1]}, & j\in\mathcal J_e,\\
 \varpi^{[3]}, & j\in\mathcal J_o,
 \end{cases}
 \label{eq:stationary-site-highest-weights}
\end{equation}
where $\varpi^{[1]}$ and $\varpi^{[3]}$ are the fundamental weights of $A_3$ defined in Appendix~\ref{app:root-weights}. Their pairings with the simple roots are
\begin{equation}
 (\alpha_1,\Lambda_j) =
 \begin{cases}
 1, & j\in\mathcal J_e,\\
 0, & j\in\mathcal J_o,
 \end{cases}
 \qquad (\alpha_3,\Lambda_j) =
 \begin{cases}
 0, & j\in\mathcal J_e,\\
 1, & j\in\mathcal J_o,
 \end{cases}
 \qquad (\alpha_2,\Lambda_j)=0.
 \label{eq:stationary-site-pairings}
\end{equation}
Thus, even levels couple directly to the first nesting level, while odd levels couple directly to the third nesting level. The second nesting level has no direct site source and mediates the color structure between them.

Using the $A_3$ Cartan matrix of Eq.~\eqref{eq:app-cartan-matrix}, Eq.~\eqref{eq:stationary-abstract-bethe} becomes
\begin{align}
 \frac{2}{g}+ \sum_{j\in\mathcal J_e} \frac{1}{w_a-\epsilon_j} - 2\sum_{a'\ne a} \frac{1}{w_a-w_{a'}} + \sum_{b=1}^{N_u} \frac{1}{w_a-u_b} &= 0,
 \label{eq:stationary-bethe-one} \\
 -2\sum_{b'\ne b} \frac{1}{u_b-u_{b'}}+ \sum_{a=1}^{N_w} \frac{1}{u_b-w_a} + \sum_{c=1}^{N_v} \frac{1}{u_b-v_c} &= 0,
 \label{eq:stationary-bethe-two} \\
 \sum_{j\in\mathcal J_o} \frac{1}{v_c-\epsilon_j}- 2\sum_{c'\ne c} \frac{1}{v_c-v_{c'}}
 + \sum_{b=1}^{N_u} \frac{1}{v_c-u_b} &= 0,
 \label{eq:stationary-bethe-three}
\end{align}
with $g=1/(\nu B)$.

Roots of the same family interact through the diagonal Cartan-matrix entries and produce the coefficient $-2$, while roots of adjacent families produce $+1$. The $w$ and $v$ families have no direct interaction because $(\alpha_1,\alpha_3)=0$. The three equations are nested rather than independent copies of a rank-one pairing problem. Setting $N_u=N_v=0$ restricts the dynamics to the first simple-root direction, with the odd levels remaining blocked, and reduces Eqs.~\eqref{eq:stationary-bethe-one}--\eqref{eq:stationary-bethe-three} to the ordinary $A_1$ Richardson--Gaudin problem. For the inverse-time protocol this is the two-component reduced BCS problem studied in Refs.~\cite{Yuzbashyan2018,Zabalo2022}. The reduction is summarized in Appendix~\ref{app:rank-one-bcs}.

The number of first-level roots is fixed by the total particle number. In the chosen highest-weight reference state, each odd level is singly occupied and contributes one fermion, while each $w$ root adds one pair. Hence,
\begin{equation}
 N=L_o+2N_w, \qquad N_w=\frac{N-L_o}{2}.
 \label{eq:stationary-first-root-count}
\end{equation}
The $u$ and $v$ roots leave the particle number unchanged. They determine how the state transforms under the residual color algebra, with Dynkin labels
\begin{equation}
 p=N_w+N_v-2N_u, \qquad q=L_o+N_u-2N_v
 \label{eq:stationary-root-counting}
\end{equation}
in the convention used here. Because of the transposition in Eq.~\eqref{eq:model-E-K-transpose}, these labels are conjugate to the physical color labels. Appendix~\ref{app:root-weights} collects the admissible root numbers and the conjugation convention.

The energy of a color-highest-weight Bethe state depends explicitly only on the first root family,
\begin{equation}
 E = \sum_{j\in\mathcal J_o}\epsilon_j + 2\sum_{a=1}^{N_w}w_a.
 \label{eq:stationary-energy-roots}
\end{equation}
The first term is the bare energy of the singly occupied odd levels in the reference state. The second term gives the contribution associated with the collective pairs through their first-level roots $w_a$. The $u$ and $v$ roots do not appear as separate terms because they resolve the internal color structure rather than changing the particle number. Their effect is nevertheless essential. They enter the first equation through the term $\sum_b 1/(w_a-u_b)$, and thereby change the allowed values of the $w$ roots. They also determine the color multiplet and select which solutions of the first equation are admissible. Notice that the absence of $u$ and $v$ from the explicit energy formula does not make these roots auxiliary decoration.

\section{Time-dependent integrability}
\label{sec:time-dependent}

We shall now allow the parameter $B$ to vary and identify it with the physical time, $ B=t,~~ t>0$. The coupling follows the inverse-time protocol $ g(t)=\frac{1}{\nu t}$, and the physical Schr\"odinger equation is
\begin{equation}
 i\frac{\partial\Psi}{\partial t}=H(t)\Psi.
 \label{eq:td-physical-schrodinger}
\end{equation}
In the Gaudin construction below, we retain the notation $B$ for the evolution coordinate, so that derivatives with respect to $B$ are equivalently derivatives with respect to physical time under the identification $B=t$. The construction is carried out on the half-line $B>0$. The point $B=0^+$ is the strong-coupling singular point of the Gaudin connection. The interaction term diverges there as $1/B$, and the scalar phase contains a logarithmic contribution proportional to $\log B$.

The construction has two parts. First, we solve a compatible auxiliary system generated by the commuting Gaudin charges. Second, we compare the Gaudin evolution with the physical BCS Hamiltonian. Their difference is a scalar in each fixed particle-number and fixed color-irrep sector, and this scalar produces the phase required for the physical wavefunction.

\subsection{The twisted Gaudin family}
\label{subsec:td-gaudin-family}

The time-dependent construction uses the commuting Gaudin family of 
Sec.~\ref{subsec:model-lax}. The parameter $B$ now serves as the evolution
 coordinate and enters through the local Cartan generators $h_j$ of Eq.~\eqref{eq:model-local-h}. Since $h_j=N_j-\frac32\id$, its eigenvalues
are $-3/2$ and $1/2$ in the even sector, corresponding to $N_j=0$ and $N_j=2$, and $-1/2$ and $3/2$ in the odd sector, corresponding to $N_j=1$ and $N_j=3$. The Cartan twist is diagonal in particle number and does not change it. The particle number is changed only by the pair generators $E_{\alpha0}$ and $E_{0\alpha}$.

The Gaudin residues and their weighted combination are
\begin{equation}
 R_j(B) = Bh_j-\frac{1}{\nu} \sum_{k\ne j} \frac{\Omega_{jk}}{\epsilon_j-\epsilon_k}, \qquad H_{\mathrm{RG}}(B) = \frac{1}{B}\sum_{j=1}^{L}\epsilon_jR_j(B),
 \label{eq:td-residues}
\end{equation}
with
\begin{equation}
 [R_j(B),R_k(B)]=0 \qquad \text{for all }j,k\text{ and all }B>0.
 \label{eq:td-residue-commutativity}
\end{equation}

The relation between the physical and auxiliary Hamiltonians follows from Eqs.~\eqref{eq:model-omega-identity} and \eqref{eq:model-H-from-charges}:
\begin{equation}
H(B) = H_{\mathrm{RG}}(B)+C(B)\id , \qquad C(B) = \frac32\sum_{j=1}^{L}\epsilon_j +\frac{D_{N,\lambda}}{\nu B}.
 \label{eq:td-scalar-shift}
\end{equation}

The quantity $D_{N,\lambda}$ is a scalar after restricting to a fixed particle-number sector and a fixed irreducible representation $\lambda$ of the residual color algebra. The particle number is fixed by the root numbers through the weight of the Bethe vector, while the color irrep is identified by imposing the corresponding highest-weight condition.

Let $\mathcal V_N$ denote the subspace of fixed total particle number $N$ in the chosen parity sector. The residual color algebra is generated by the global color operators. Its two simple-root raising generators are
\begin{equation}
 \mathcal E_{\alpha_2} = \sum_{j=1}^{L}E^{(j)}_{12}, \qquad \mathcal E_{\alpha_3} = \sum_{j=1}^{L}E^{(j)}_{23}.
 \label{eq:td-global-color-raising}
\end{equation}
Because of the transposition in Eq.~\eqref{eq:model-E-K-transpose}, these are the conjugates of the physical color raising operators, consistent with the conjugation of the Dynkin labels recorded in Eq.~\eqref{eq:stationary-root-counting}. We define the color-highest-weight subspace of weight $\mu$ as
\begin{equation}
 \mathcal V_{N,\lambda}^{\mathrm{hw}}
 = \left\{
 \Psi\in\mathcal V_N \;\middle|\;
 \mathcal E_{\alpha_2}\Psi=0,\quad
 \mathcal E_{\alpha_3}\Psi=0,\quad
 \mathcal E_{aa}\Psi=\mu_a\Psi,\quad a=0,\dots,3
 \right\}.
 \label{eq:td-highest-weight-subspace}
\end{equation}
The weight $\mu=\sum_a\mu_a\mathbf e_a$ specifies the eigenvalues
of the global diagonal generators
$\mathcal E_{aa}=\sum_j E^{(j)}_{aa}$ introduced in
Eq.~\eqref{eq:model-global-generators}. In the fermionic realization,
these generators have a direct physical meaning. Summing
Eq.~\eqref{eq:model-su4-map} over all levels, we obtain
\begin{equation}
 \mathcal E_{00}=-\frac12\left(N-\frac32L\id\right),\qquad
\mathcal E_{11}=-N_R+\tfrac12N-\tfrac14L\id \ \text{(and similarly for }G,B).
 \label{eq:td-global-diagonal}
\end{equation}
Thus, specifying the weight $\mu$ is equivalent
to specifying the three color populations, which in turn fix
the total particle number $N=N_R+N_G+N_B$.
For a color-highest-weight state, these populations also determine
the Dynkin labels $(p,q)$ of the residual $\mathfrak{sl}(3)$
representation in the convention of
Eq.~\eqref{eq:stationary-root-counting},
\begin{equation}
p=\mu_1-\mu_2=N_G-N_R,\qquad q=\mu_2-\mu_3=N_B-N_G.
 \label{eq:td-dynkin-labels}
\end{equation}
The Casimir condition is then implied and need not be imposed
separately. On this subspace,
\begin{equation}
 C_2^{\mathrm{SU}(3)}\Psi =C_2^{\mathrm{SU}(3)}(\lambda)\Psi, \qquad C(B)\Psi = \left( \frac32\sum_{j=1}^{L}\epsilon_j +\frac{D_{N,\lambda}}{\nu B} \right)\Psi .
 \label{eq:td-casimir-sector}
\end{equation}

The residual color generators commute with the Gaudin charges. Notice that
\begin{equation}
 [\mathcal E_{\alpha_r},\Omega_{jk}]=0, \qquad [\mathcal E_{\alpha_r},E^{(j)}_{00}]=0, \qquad r=2,3,
 \label{eq:td-color-commutation}
\end{equation}
and hence
\begin{equation}
 [\mathcal E_{\alpha_r},R_j(B)]=0, \qquad [\mathcal E_{\alpha_r},H_{\mathrm{RG}}(B)]=0.
 \label{eq:td-color-charge-commutation}
\end{equation}
Thus, the color-highest-weight property is preserved by the evolution.

A generic physical state need not be a color-highest-weight state. We apply the construction separately to each highest-weight sector. The remaining members of a color multiplet are obtained by acting with global color-lowering operators, and a general initial state is obtained by superposing the resulting solutions. This decomposition is applied across different particle-number, color, and parity sectors when the initial state contains more than one of these sectors.

\subsection{Compatible multi-time equations}
\label{subsec:td-multitime}

The single-particle energies $\epsilon_j$ are treated as auxiliary coordinates in a compatible multi-time system. The level-variable equations are
\begin{equation}
 i\frac{\partial\Psi}{\partial\epsilon_j} =R_j(B)\Psi, \qquad j=1,\ldots,L.
 \label{eq:td-epsilon-KZ}
\end{equation}
The compatible evolution in the $B$ direction is
\begin{equation}
 i\frac{\partial\Psi}{\partial B}=H_{\mathrm{RG}}(B)\Psi,
 \label{eq:td-B-Gaudin}
\end{equation}
and its realization by the integral solution is established explicitly in Sec.~\ref{subsec:td-B-evolution}. The equations involving $\partial_{\epsilon_j}$ are auxiliary KZ equations~\cite{Knizhnik1984,Yuzbashyan2018}. They do not describe independent physical time evolutions. They provide the flat commuting connection used to construct the integral solution.

For $j\ne k$, direct differentiation gives
\begin{equation}
 \frac{\partial R_j}{\partial\epsilon_k} =-\frac{\Omega_{jk}} {\nu(\epsilon_j-\epsilon_k)^2}
 =\frac{\partial R_k}{\partial\epsilon_j}.
 \label{eq:td-flatness-level}
\end{equation}
Using
\begin{equation}
 H_{\mathrm{RG}}(B) = \sum_{k=1}^{L}\epsilon_k h_k -\frac{1}{2\nu B}\sum_{k\ne\ell}\Omega_{k\ell},
 \label{eq:td-weighted-HRG}
\end{equation}
the second term has no dependence on the level variables. Hence,
\begin{equation}
 \frac{\partial R_j}{\partial B} =h_j =\frac{\partial H_{\mathrm{RG}}}{\partial\epsilon_j}.
 \label{eq:td-flatness-B}
\end{equation}
Together with
\begin{equation}
 [R_j,R_k]=0, \qquad [R_j,H_{\mathrm{RG}}]=0,
 \label{eq:td-flatness-commutators}
\end{equation}
these are the zero-curvature conditions for the multi-time system. They
ensure that Eqs.~\eqref{eq:td-epsilon-KZ} and \eqref{eq:td-B-Gaudin} are
compatible, so that a single state $\Psi(\vect\epsilon,B)$ can satisfy all of
them simultaneously. Equivalently, within the region $B>0$ with a fixed
ordering of the levels, the evolution between two points of the parameter
space $(B,\epsilon_1,\ldots,\epsilon_L)$ is independent of the path, so a
change of the coupling can be traded for a deformation of the single-particle
spectrum~\cite{Sinitsyn2018}. Our construction uses this structure as follows.
We first solve the level-variable equations by the integral representation of
Sec.~\ref{subsec:td-SV-integral}. The auxiliary $B$ evolution is then
recovered from the homogeneous dependence of that solution on the scaled
variables $x_j=B\epsilon_j$: since $\partial_B\Psi=B^{-1}\sum_j\epsilon_j
\partial_{\epsilon_j}\Psi$, evolving in $B$ at fixed $\epsilon_j$ is equivalent
to a uniform dilation of the spectrum at fixed coupling. Path independence is
also behind the spectrum independence of the transition probabilities
discussed in Appendix~\ref{subsec:F-integrability}.

\subsection{Nested Bethe roots and the Yang--Yang function}
\label{subsec:td-yang-yang}

We now construct solutions of the compatible system of
Sec.~\ref{subsec:td-multitime}. In the stationary problem, an eigenvector of
the Gaudin charges is obtained by acting on a reference state with lowering
operators whose spectral parameters, the Bethe roots, satisfy the Bethe
equations. If the roots do not satisfy them, the action of $R_j$ produces,
besides the eigenvalue term, additional terms proportional to the residuals of
the Bethe equations. The KZ equations are solved differently: the roots are not
fixed but integrated over, with a scalar weight chosen such that these
additional terms become total derivatives in the roots and integrate to zero.
The solution therefore has the form of an integral over the roots of a scalar
factor $e^{-iS/\nu}$ multiplied by a vector-valued off-shell Bethe vector.
The vector part is constructed in Sec.~\ref{subsec:td-off-shell-vector}, and the
integral in Sec.~\ref{subsec:td-SV-integral}. Here and in
Sec.~\ref{subsec:td-master-function} we construct the scalar function $S$.
The requirement on $S$ is that its derivatives with respect to the roots
reproduce the residuals of the Bethe equations. Its root-dependent part is
therefore the Yang--Yang function of the stationary problem, whose critical
points are the stationary Bethe roots. The three root families of
Sec.~\ref{subsec:stationary-roots} thus reappear as integration variables, and
the stationary solutions are recovered as the critical points of the
integrand.

The root-dependent part of the twisted Yang--Yang function is
\begin{align}
 S_{\mathrm{root}}
 = & \sum_{a=1}^{N_w}\sum_{j\in\mathcal J_e}\log(\epsilon_j-w_a) +\sum_{c=1}^{N_v}\sum_{j\in\mathcal J_o}\log(\epsilon_j-v_c) \nonumber\\
 &-2\sum_{a<a'}\log(w_a-w_{a'}) -2\sum_{b<b'}\log(u_b-u_{b'}) -2\sum_{c<c'}\log(v_c-v_{c'}) \nonumber\\
 &+\sum_{a=1}^{N_w}\sum_{b=1}^{N_u}\log(w_a-u_b) +\sum_{b=1}^{N_u}\sum_{c=1}^{N_v}\log(u_b-v_c) +2\nu B\sum_{a=1}^{N_w}w_a .
 \label{eq:td-root-action}
\end{align}
Its terms follow the $A_3$ pattern of the stationary equations. The first and third families couple to the even and odd local representations, the terms within one family carry the diagonal Cartan entries, the $w$--$u$ and $u$--$v$ terms come from adjacent nodes, and no direct $w$--$v$ term occurs.

By Eq.~\eqref{eq:stationary-twist-pairings}, $\alpha_1(h)=-2$ and
$\alpha_2(h)=\alpha_3(h)=0$, so only the $w$ roots couple directly to $B$,
through the term $2\nu B\sum_a w_a$. The nested Bethe equations
\eqref{eq:stationary-bethe-one}--\eqref{eq:stationary-bethe-three} are the
critical-point conditions of $S_{\mathrm{root}}$, after using $2/g=2\nu B$.

We write terms within one family as unordered pair sums. Replacing one of them by an ordered double sum changes the function only by a root-independent branch constant from $\log(-1)$. Its derivatives are unchanged, so the Bethe equations do not change. The unordered convention fixes the branch of the multivalued integrand.

\subsection{The full master function}
\label{subsec:td-master-function}

The root-dependent function $S_{\mathrm{root}}$ already has the Bethe equations
as its critical-point conditions. For the level-variable KZ equations, we also
need the root-independent part. 
As in Sec.~\ref{subsec:stationary-roots}, $t_1,\ldots,t_{N_{\mathrm{root}}}$
denote all roots collectively and $c(\ell)$ the family of $t_\ell$. The full master function is
\begin{align}
 S_{\mathrm{KZ}}
 = & \nu B\sum_{j=1}^{L}\Lambda_j(h)\epsilon_j -\nu B\sum_{\ell=1}^{N_{\mathrm{root}}} \alpha_{c(\ell)}(h)t_\ell
 \nonumber\\
 &-\sum_{j<k}(\Lambda_j,\Lambda_k)\log(\epsilon_j-\epsilon_k) +\sum_{\ell,j}(\alpha_{c(\ell)},\Lambda_j) \log(\epsilon_j-t_\ell) \nonumber\\
 &-\sum_{\ell<m}(\alpha_{c(\ell)},\alpha_{c(m)}) \log(t_\ell-t_m).
 \label{eq:td-full-master}
\end{align}

Its derivatives with respect to the roots are
\begin{equation}
 Q_\ell =\frac{\partial S_{\mathrm{KZ}}}{\partial t_\ell},
 \label{eq:td-root-residual-definition}
\end{equation}
and give the residuals of Eqs.~\eqref{eq:stationary-bethe-one}--\eqref{eq:stationary-bethe-three}. Thus, the Bethe equations are $Q_\ell=0$ for all roots. The level derivatives are
\begin{equation}
 \frac{\partial S_{\mathrm{KZ}}}{\partial\epsilon_j} =\nu B\Lambda_j(h) -\sum_{k\ne j}\frac{(\Lambda_j,\Lambda_k)}{\epsilon_j-\epsilon_k} +\sum_\ell\frac{(\alpha_{c(\ell)},\Lambda_j)}{\epsilon_j-t_\ell}.
 \label{eq:td-master-level-derivative}
\end{equation}
The site--site and site--root logarithms are required for the complete KZ solution. They do not produce additional Bethe equations for the roots.

We separate the full function into a site part and a root part,
\begin{equation}
 S_{\mathrm{KZ}}=S_{\mathrm{site}}+S_{\mathrm{root}},
 \label{eq:td-master-decomposition}
\end{equation}
where the site part is
\begin{equation}
 S_{\mathrm{site}} = \nu B\sum_{j=1}^{L}\Lambda_j(h)\epsilon_j -\sum_{j<k}(\Lambda_j,\Lambda_k)
 \log(\epsilon_j-\epsilon_k),
 \label{eq:td-site-master}
\end{equation}
and $S_{\mathrm{root}}$ is the root-dependent function in Eq.~\eqref{eq:td-root-action}. The site part is independent of the roots and does not enter the Bethe equations obtained by differentiating with respect to the roots. It must nevertheless be kept because the KZ connection differentiates with respect to the level variables $\epsilon_j$.

The singularities of the KZ connection determine the logarithmic structure of the master function. A root--site collision gives a pole at $t_\ell=\epsilon_j$, a root--root collision gives a pole at
$t_\ell=t_m$, and a site--site collision gives a pole at $\epsilon_j=\epsilon_k$. The logarithmic terms in Eq.~\eqref{eq:td-full-master} produce these poles upon differentiation, while the terms linear in $B$ encode the Cartan twist. Thus, the root action gives the Bethe equations, while the full function gives the differential KZ system.

Setting $ x_j=B\epsilon_j$ and $z_\ell=Bt_\ell$, the scaled master function can be written as
\begin{align}
 \mathscr S(\vect z;\vect x)
 = & \nu\sum_{j=1}^{L}\Lambda_j(h)x_j -\nu\sum_{\ell=1}^{N_{\mathrm{root}}} \alpha_{c(\ell)}(h)z_\ell -\sum_{j<k}(\Lambda_j,\Lambda_k)\log(x_j-x_k) +\sum_{\ell,j}(\alpha_{c(\ell)},\Lambda_j)\log(x_j-z_\ell)
 \nonumber\\
 &-\sum_{\ell<m}(\alpha_{c(\ell)},\alpha_{c(m)}) \log(z_\ell-z_m).
 \label{eq:td-scaled-master}
\end{align}
Only the first root family appears in the twist (second) term. It is $2\nu\sum_a z_a$ in scaled variables and $2\nu B\sum_aw_a$ in the original variables.

\subsection{The off-shell Bethe vector}
\label{subsec:td-off-shell-vector}

The scalar master function is multiplied by a vector-valued off-shell Bethe vector. Let $f_1$, $f_2$, and $f_3$ be the simple-root lowering generators of Eq.~\eqref{eq:app-lowering-generators}. At every level, we choose a local highest-weight vector $\Phi_j$ and define
\begin{equation}
 \Phi_0=\bigotimes_{j=1}^{L}\Phi_j .
 \label{eq:td-reference-vector}
\end{equation}

For an even level, $\Phi_j=|0\rangle_j$. For an odd level, we choose
\begin{equation}
 \Phi_j=c^\dagger_{j3}|0\rangle_j ,
 \label{eq:td-odd-highest-vector}
\end{equation}
which is the highest-weight vector of the local antifundamental representation in that convention. The local lowering chain is
\begin{equation}
 c^\dagger_{j3}|0\rangle_j \longrightarrow -c^\dagger_{j2}|0\rangle_j \longrightarrow c^\dagger_{j1}|0\rangle_j
 \longrightarrow |123\rangle_j .
 \label{eq:td-odd-chain}
\end{equation}
The state $c^\dagger_{j1}|0\rangle_j$ used in the blocking example is the
highest-weight vector with respect to the physical color generators. Because
of the transposition in Eq.~\eqref{eq:model-E-K-transpose}, the highest-weight
vector in the present $\mathfrak{sl}(4)$ convention is instead
$c^\dagger_{j3}|0\rangle_j$; the two conventions are related by the
interchange of colors $1$ and $3$ used in Appendix~\ref{app:four-state}.

Each term of the off-shell Bethe vector below is specified by distributing
the roots among the levels. For an ordered list of root labels whose lowering
operators act on level $j$,
\begin{equation}
 I_j=(\ell_1^j,\ldots,\ell_{m_j}^j),
 \label{eq:td-local-list}
\end{equation}
define
\begin{equation}
 W_{I_j}(\epsilon_j) = \frac{1} {(t_{\ell_1^j}-t_{\ell_2^j})\cdots (t_{\ell_{m_j-1}^j}-t_{\ell_{m_j}^j})
 (t_{\ell_{m_j}^j}-\epsilon_j)}, \qquad W_{\varnothing}=1 .
 \label{eq:td-local-weight}
\end{equation}
The corresponding ordered product of local lowering operators is
\begin{equation}
 F_{I_j}\Phi_j = f_{c(\ell_1^j)}^{(j)}\cdots f_{c(\ell_{m_j}^j)}^{(j)}\Phi_j .
 \label{eq:td-local-lowering-product}
\end{equation}
The rightmost generator acts first, as usual.

An ordered partition of the complete set of root labels is a collection
\begin{equation}
 I=(I_1;\ldots;I_L)
 \label{eq:td-ordered-partition}
\end{equation}
such that every root label occurs exactly once in one of the lists $I_j$. We define the vector-valued off-shell Bethe vector by
\begin{equation}
 \Xi_{\mathrm{SV}}(\vect t;\vect\epsilon) = \sum_{I=(I_1;\ldots;I_L)} \left[\prod_{j=1}^{L}W_{I_j}(\epsilon_j)\right] \bigotimes_{j=1}^{L}\left(F_{I_j}\Phi_j\right).
 \label{eq:td-SV-vector}
\end{equation}
Each root describes a single collective excitation, delocalized over the
levels; a given term of the sum places it on one level, and the sum over
ordered partitions restores its collective character.

Terms for which the ordered product of lowering operators annihilates the local highest-weight state vanish. The ordered sum is important because adjacent simple-root lowering generators need not commute. It contains the composite-root contributions generated by
\begin{equation}
 [f_1,f_2], \qquad [f_2,f_3], \qquad [f_3,[f_2,f_1]].
 \label{eq:td-composite-root-commutators}
\end{equation}
For two roots on the same level, this is seen from
\begin{align}
\frac{f_rf_s}{(t_1-t_2)(t_2-\epsilon_j)} +\frac{f_sf_r}{(t_2-t_1)(t_1-\epsilon_j)} = \frac{f_rf_s}{(t_1-\epsilon_j)(t_2-\epsilon_j)} +\frac{[f_r,f_s]}{(t_1-t_2)(t_1-\epsilon_j)}.
 \label{eq:td-two-root-ordering}
\end{align}
For adjacent families, the second term is a composite-root contribution. For the nonadjacent families, $[f_1,f_3]=0$, and only the product term remains.

\subsection{The Schechtman--Varchenko integral}
\label{subsec:td-SV-integral}

The vector $\Xi_{\mathrm{SV}}$ is off shell. Its roots are independent integration variables and need not satisfy the Bethe equations. For a root $t_\ell$ and a level $j$, let $U_{j\ell}$ be the part of the sum in Eq.~\eqref{eq:td-SV-vector} for which the label $\ell$ belongs to the list $I_j$. The root need not be the last entry of that list. The vectors $U_{j\ell}$ collect the terms according to the level to which the root is assigned. Since every root label occurs in exactly one list, the variable $t_\ell$ enters such a term only through $W_{I_j}$.

The off-shell action of the Gaudin residue is
\begin{equation}
 R_j(B)\Xi_{\mathrm{SV}} =\frac{h_j^{\mathrm{dir}}}{\nu}\Xi_{\mathrm{SV}} +\frac{1}{\nu}\sum_{\ell=1}^{N_{\mathrm{root}}}Q_\ell U_{j\ell},
 \label{eq:td-off-shell-action}
\end{equation}
where
\begin{equation}
 h_j^{\mathrm{dir}}=\frac{\partial S_{\mathrm{KZ}}}{\partial\epsilon_j}, \qquad Q_\ell=\frac{\partial S_{\mathrm{KZ}}}{\partial t_\ell}.
 \label{eq:td-h-dir}
\end{equation}
The same auxiliary vectors also organize the derivative of the vector part,
\begin{equation}
 \frac{\partial\Xi_{\mathrm{SV}}}{\partial\epsilon_j} =-\sum_{\ell=1}^{N_{\mathrm{root}}} \frac{\partial U_{j\ell}}{\partial t_\ell}.
 \label{eq:td-vector-derivative}
\end{equation}
Define
\begin{equation}
 \chi(\vect t;\vect\epsilon,B) =\exp\left[-\frac{i}{\nu}S_{\mathrm{KZ}}(\vect t;\vect\epsilon,B)\right].
 \label{eq:td-integrating-factor}
\end{equation}
Combining these two identities gives
\begin{equation}
 \left(i\frac{\partial}{\partial\epsilon_j}-R_j(B)\right) \left[\chi\Xi_{\mathrm{SV}}\right] =-i\sum_{\ell=1}^{N_{\mathrm{root}}} \frac{\partial}{\partial t_\ell}\left[\chi U_{j\ell}\right].
 \label{eq:td-total-derivative}
\end{equation}
No Bethe equation is imposed here. This is why the identity is useful for the integral solution; the relation between off-shell Gaudin Bethe vectors and KZ solutions is discussed in Refs.~\cite{Babujian1993,Babujian1994,BabujianKitaev1998,Fioretto2014,salom2019generalized}. A direct derivation for the present rank-three construction is given in Appendix~\ref{app:off-shell}.

Let $\Gamma$ be the multidimensional integration cycle for the roots $\vect t=(t_1,\ldots,t_{N_{\rm root}})$. It lies in the configuration space
\begin{equation}
 \mathcal X_{\vect\epsilon} = \mathbb C^{N_{\mathrm{root}}} \setminus \left[ \bigcup_{\ell<m}\{t_\ell=t_m\} \cup \bigcup_{\ell,j}\{t_\ell=\epsilon_j\} \right],
 \label{eq:td-configuration-space}
\end{equation}
and is chosen so that the total derivatives in Eq.~\eqref{eq:td-total-derivative} give no boundary contribution. Its scaling with $B$ is specified below through the scaled cycle $\widetilde\Gamma$.

Apart from the rational weight function, the multivalued part of the integrand is
\begin{align}
 \exp\left[-\frac{i}{\nu}S_{\mathrm{KZ}}\right]
 =& \exp\left[-iB\sum_j\Lambda_j(h)\epsilon_j\right]\exp\left[iB\sum_\ell\alpha_{c(\ell)}(h)t_\ell\right] \nonumber\\
 &\times \prod_{j<k}(\epsilon_j-\epsilon_k)^{{i(\Lambda_j,\Lambda_k)}/{\nu}} \prod_{\ell,j}(\epsilon_j-t_\ell)^{{-i(\alpha_{c(\ell)},\Lambda_j)}/{\nu}}\prod_{\ell<m}(t_\ell-t_m)^{{i(\alpha_{c(\ell)},\alpha_{c(m)})}/{\nu}} .
 \label{eq:td-multivalued-factor}
\end{align}
Since $\alpha_1(h)=-2$ and $\alpha_2(h)=\alpha_3(h)=0$
[Eq.~\eqref{eq:stationary-twist-pairings}], the second exponential reduces to
$\exp(-2iB\sum_aw_a)$, so only the $w$ variables enter the $B$-dependent exponential factor. The remaining roots enter only through power-law factors at infinity. The convergence conditions and branch choices required for the integration cycles are specified in Appendix~\ref{app:cycles}.

The auxiliary wavefunction is
\begin{equation}
 \Psi_\Gamma(\vect\epsilon,B) = \frac{B^{i\mathfrak c/\nu}}{(2\pi i)^{N_{\mathrm{root}}}} \int_\Gamma \exp\left[-\frac{i}{\nu}S_{\mathrm{KZ}}(\vect t;\vect\epsilon,B)\right] \Xi_{\mathrm{SV}}(\vect t;\vect\epsilon) \mathrm dt_1\cdots\mathrm dt_{N_{\mathrm{root}}},
 \label{eq:td-integral}
\end{equation}
where the prefactor compensates the additional logarithmic term produced by the rescaling. The scaling relation is
\begin{equation}
 S_{\mathrm{KZ}}(\vect t;\vect\epsilon,B) =\mathscr S(B\vect t;B\vect\epsilon)+\mathfrak c\log B,
 \label{eq:td-master-scaling}
\end{equation}
with
\begin{equation}
 \mathfrak c =\sum_{j<k}(\Lambda_j,\Lambda_k) -\sum_{\ell,j}(\alpha_{c(\ell)},\Lambda_j) +\sum_{\ell<m}(\alpha_{c(\ell)},\alpha_{c(m)}).
 \label{eq:td-scaling-constant}
\end{equation}
The total derivatives vanish after integration over an admissible cycle. Hence,
\begin{equation}
 i\frac{\partial\Psi_\Gamma}{\partial\epsilon_j} =R_j(B)\Psi_\Gamma.
\label{eq:td-integral-KZ}
\end{equation}

The off-shell Bethe vector is not, in general, a color-highest-weight vector. In particular,
\begin{equation}
 \mathcal E_{\alpha_r}\Xi_{\mathrm{SV}}\ne0, \qquad r=2,3,
 \label{eq:td-off-shell-nonhighest-weight}
\end{equation}
for generic values of the Bethe-root variables. The integrated wavefunction nevertheless becomes color-highest-weight because the nonvanishing action of a global color-raising operator on the full integrand is a total derivative in the Bethe-root variables:
\begin{equation}
 \mathcal E_{\alpha_r} \left[\chi\Xi_{\mathrm{SV}}\right] =-i\sum_{\ell=1}^{N_{\mathrm{root}}} \frac{\partial}{\partial t_\ell} \left[\chi Y_{r\ell}\right], \qquad r=2,3,
 \label{eq:td-highest-weight-total-derivative}
\end{equation}
where $Y_{r\ell}$ are auxiliary vectors obtained from the ordered weight
function. They are obtained in the same way as the $U_{j\ell}$ above, by collecting
the terms in which the raising generator acts on the ordered product containing the root $t_\ell$. For an admissible cycle, these total derivatives give no boundary contribution. The non-highest-weight contributions cancel after integration, and Eq.~\eqref{eq:td-highest-weight-total-derivative} gives
\begin{equation}
 \mathcal E_{\alpha_2}\Psi_\Gamma=0, \qquad \mathcal E_{\alpha_3}\Psi_\Gamma=0.
 \label{eq:td-highest-weight-integral}
\end{equation}
These conditions involve only the residual color algebra. The roots $\alpha_2$ and $\alpha_3$ act within the physical color block $(1,2,3)$, whereas $\alpha_1$ connects the auxiliary direction $0$ to the color sector. The twist preserves the $\mathfrak{sl}(3)$ color algebra but not the full $\mathfrak{sl}(4)$ raising algebra, since $\alpha_2(h)=\alpha_3(h)=0$ while $\alpha_1(h)\ne0$. We impose the highest-weight conditions only for the residual color algebra and
not for the $\alpha_1$ direction. This is the highest-weight property of the Schechtman--Varchenko construction restricted to the subalgebra that commutes with the twist~\cite{Schechtman1990,Varchenko}. Different admissible cycles give different solutions of the same KZ system.

\subsection{Recovering the $B$ evolution}
\label{subsec:td-B-evolution}

We first define the scaled integral
\begin{equation}
 \widetilde\Psi_{\widetilde\Gamma}(\vect x) =\frac{1}{(2\pi i)^{N_{\mathrm{root}}}} \int_{\widetilde\Gamma} \exp\left[-\frac{i}{\nu}\mathscr S(\vect z;\vect x)\right]
 \Xi_{\mathrm{SV}}(\vect z;\vect x) \mathrm dz_1\cdots\mathrm dz_{N_{\mathrm{root}}}.
 \label{eq:td-scaled-integral}
\end{equation}
We choose the scaled cycle $\widetilde\Gamma$ first and transport it continuously as the scaled level variables change, without crossing the excluded positions or changing the branch of the integrand. The cycle in the original variables is then
\begin{equation}
 \Gamma(B)=B^{-1}\widetilde\Gamma .
 \label{eq:td-cycle-scaling}
\end{equation}
We do not differentiate the scaled cycle in the chain-rule argument.

The ordered weight function scales as
\begin{equation}
 \Xi_{\mathrm{SV}}(\vect t;\vect\epsilon) =B^{N_{\mathrm{root}}} \Xi_{\mathrm{SV}}(\vect z;\vect x),
 \label{eq:td-weight-scaling}
\end{equation}
and the Jacobian satisfies
\begin{equation}
 \mathrm dt_1\cdots\mathrm dt_{N_{\mathrm{root}}} =B^{-N_{\mathrm{root}}} \mathrm dz_1\cdots\mathrm dz_{N_{\mathrm{root}}}.
 \label{eq:td-jacobian-scaling}
\end{equation}

Define
\begin{equation}
 \mathcal G_j(\vect x) =-\nu h_j +\sum_{k\ne j}\frac{\Omega_{jk}}{x_j-x_k},
 \qquad\text{so that}\qquad
 R_j(B)=-\frac{B}{\nu}\mathcal G_j(B\vect\epsilon).
 \label{eq:td-scaled-residue}
\end{equation}
With $\kappa=i\nu$, the integrand of Eq.~\eqref{eq:td-scaled-integral} is
\begin{equation}
 \mathcal F(\vect z;\vect x) =\exp\left[\frac{1}{\kappa}\mathscr S(\vect z;\vect x)\right] \Xi_{\mathrm{SV}}(\vect z;\vect x).
 \label{eq:td-scaled-integrand}
\end{equation}
Rewriting the total-derivative identity~\eqref{eq:td-total-derivative} in the
scaled variables, using Eq.~\eqref{eq:td-master-scaling} and the homogeneity of
$\Xi_{\mathrm{SV}}$ and $U_{j\ell}$, gives
\begin{equation}
\left( \kappa\frac{\partial}{\partial x_j} +\mathcal G_j(\vect x) \right)\mathcal F
 = -\kappa \sum_{\ell=1}^{N_{\mathrm{root}}} \frac{\partial}{\partial z_\ell} \left[
 \exp\left(\frac{1}{\kappa}\mathscr S\right) U_{j\ell}(\vect z;\vect x) \right].
 \label{eq:td-scaled-off-shell-identity}
\end{equation}
The term independent of $\kappa$ is the off-shell Gaudin action, and the term
proportional to $\kappa$ is the derivative identity for the ordered weight
function. Integrating over $\widetilde\Gamma$, the right-hand side gives no
boundary contribution, and the scaled integral satisfies the scaled KZ equations
\begin{equation}
 i\frac{\partial\widetilde\Psi}{\partial x_j} =-\frac{1}{\nu}\mathcal G_j(\vect x)\widetilde\Psi .
 \label{eq:td-scaled-KZ}
\end{equation}

Using the scaling relation, the Jacobian, and the homogeneity of the weight function gives
\begin{equation}
 \Psi_\Gamma(\vect\epsilon,B) =\widetilde\Psi_{\widetilde\Gamma}(B\vect\epsilon).
 \label{eq:td-scaled-solution}
\end{equation}
There is no remaining scalar factor, because the prefactor in
Eq.~\eqref{eq:td-integral} cancels the factor generated by the additional $\mathfrak c\log B$ term in Eq.~\eqref{eq:td-master-scaling}.

The chain rule now gives
\begin{equation}
 \frac{\partial\Psi_\Gamma}{\partial B} =\sum_{j=1}^{L}\epsilon_j
 \frac{\partial\widetilde\Psi_{\widetilde\Gamma}}{\partial x_j}.
 \label{eq:td-B-chain-rule}
\end{equation}
Using Eq.~\eqref{eq:td-scaled-KZ} together with
\begin{equation}
 H_{\mathrm{RG}}(B) =-\frac{1}{\nu B}\sum_{j=1}^{L}x_j\mathcal G_j(\vect x),
 \label{eq:td-scaled-HRG}
\end{equation}
we obtain
\begin{equation}
 i\frac{\partial\Psi_\Gamma}{\partial B} =H_{\mathrm{RG}}(B)\Psi_\Gamma.
 \label{eq:td-auxiliary-B-equation}
\end{equation}

\subsection{The physical BCS wavefunction}
\label{subsec:td-physical-wavefunction}

In a fixed $(N,\lambda)$ sector, Eq.~\eqref{eq:td-scalar-shift} relates the physical and auxiliary Hamiltonians by the scalar $C(B)$. We define
\begin{equation}
 \Theta_{N,\lambda}(B) =\frac32B\sum_{j=1}^{L}\epsilon_j +\frac{D_{N,\lambda}}{\nu}\log B, \qquad B>0,
 \label{eq:td-phase}
\end{equation}
so that
\begin{equation}
 \frac{\mathrm d\Theta_{N,\lambda}}{\mathrm dB} =\frac32\sum_{j=1}^{L}\epsilon_j +\frac{D_{N,\lambda}}{\nu B} =C(B).
 \label{eq:td-phase-derivative}
\end{equation}
The physical wavefunction is
\begin{equation}
 \Psi_{\mathrm{phys}}(\vect\epsilon,B) =e^{-i\Theta_{N,\lambda}(B)} \Psi_\Gamma(\vect\epsilon,B).
 \label{eq:td-physical-wavefunction}
\end{equation}
Differentiating and using Eq.~\eqref{eq:td-auxiliary-B-equation} gives
\begin{align}
 i\frac{\partial\Psi_{\mathrm{phys}}}{\partial B}
 = \left[ \frac{\mathrm d\Theta_{N,\lambda}}{\mathrm dB} +H_{\mathrm{RG}}(B) \right]\Psi_{\mathrm{phys}} =H(B)\Psi_{\mathrm{phys}}.
 \label{eq:td-physical-equation}
\end{align}
The scalar phase is fixed by the operator relation between the physical and auxiliary Hamiltonians. It is not an additional dynamical assumption.

The construction can now be summarized. The commuting Gaudin charges determine the auxiliary connection. The nested off-shell Bethe vector gives the vector part of the integrand, and the master function gives the scalar integrating factor. The off-shell identity turns the level-variable equations into total derivatives, whose integrals vanish on admissible cycles. The scaling relation gives the auxiliary $B$ evolution, and the scalar phase converts it into the physical BCS evolution. The KZ equations, their hypergeometric integral solutions, the Bethe
equations obtained from derivatives of the master function, and the off-shell Bethe Ansatz identity enter at these respective
stages~\cite{Knizhnik1984,Schechtman1990,Feigin1994,Babujian1994}. The compatible time-dependent embedding and its inverse-time BCS realization are described in Refs.~\cite{Sinitsyn2018,Yuzbashyan2018}.

We have obtained an exact formal representation of the nonstationary wavefunction for the inverse-time protocol. A particular initial state requires the corresponding admissible cycle or linear combination of cycles. We do not construct these cycles explicitly here, nor do we count independent cycles against the dimension of a given sector. The construction does not, by itself, yield a large-$B$ asymptotic expansion, a thermodynamic phase diagram, or explicit long-time correlators. These require a separate analysis of the integral, the cycle decomposition, and the relevant observables. In Appendix~\ref{app:four-state}, we solve the physical time evolution directly in a four-state sector and use the compatible auxiliary equation to obtain the dependence of the asymptotic probabilities on the relative level spacings.

\section{Conclusion and outlook}
\label{sec:conclusion}

We have constructed an exact formal solution of the time-dependent Schr\"odinger equation for the $\mathrm{SU}(3)$-symmetric reduced BCS model with inverse-time coupling $g(t)=1/(\nu t)$. The solution applies to any number of levels and retains all three families of roots of the stationary Richardson--Gaudin problem. The number of roots in the first family counts the pairs added to the reference state, while the other two families describe the color degrees of freedom. We obtain the wavefunction as a contour integral of the nested off-shell Bethe vector multiplied by a scalar factor determined by the master function. The Gaudin--Knizhnik--Zamolodchikov equations give compatible evolution in physical time and in the single-particle energies. After including the sector-dependent scalar phase, the contour integral satisfies the Schr\"odinger equation for the physical pairing Hamiltonian.

The four-state sector appears to be a new Type~1 integrable hyperbolic Landau--Zener model~\cite{OwusuYuzbashyan2011Types,YuzbashyanShastry2013Types,LinSinitsyn2014LZC,Patra2015LZ,Shastry2026Weyl}. We determine its transition probabilities from the strong-coupling ground state. At fixed level ordering, the probabilities for distinct final energies depend only on the sweep parameter and not on the level spacings, as in other integrable time-dependent models~\cite{Sinitsyn2018,Li2018Annealing,Zabalo2022}. The probabilities for individual states within the degenerate color subspace nevertheless depend on the ratio of level spacings. In the two-component model, the occupation probabilities are also spectrum independent, while the outgoing phases depend on the level spacings~\cite{Zabalo2022}.

Local fermion parities restrict the dynamics. The breached-pairing and unbreached-pairing ground states discussed in Ref.~\cite{Errea2009} belong to different parity sectors. A state initialized in one of these sectors cannot evolve into a state in the other under the pairing Hamiltonian, even if the instantaneous ground state changes sector at their level crossing. This constraint holds even for an arbitrarily slow sweep. The exact solution could be used to calculate the resulting excitation energy and color-resolved occupations.

To use the general solution for a given many-body initial state, one must identify the appropriate integration cycle or linear combination of cycles. A next step is to find these cycles for initial states of physical interest and calculate the pair density matrices and color-resolved occupations during the sweep. These quantities would show how the relative strengths of pairing correlations in the three channels change as the attraction is reduced, and how much of the initial pairing structure survives. Unlike in the two-component reduced BCS model, singly occupied levels remain active under pair scattering. Pairing in one channel can change the blocking of another. A comparison of the exact quantum and mean-field dynamics would extend the analysis of Ref.~\cite{Zabalo2022} to three coupled pairing channels.

One can also treat weak differences between the three coupling strengths as a perturbation about the exact symmetric solution. This would allow one to study whether pairing correlations in an initially favored channel persist when another channel becomes energetically favored. Such a calculation requires additional matrix elements and is left for future work.

\section*{Acknowledgements}

\paragraph{Funding information}
PK was supported by the Swiss National Science Foundation under Division II (Grant No. 200020-219400). 

\paragraph{Use of artificial intelligence tools}
The authors used ChatGPT (GPT-5.6 Sol, OpenAI) as a tool in developing the four-state calculation presented in Appendix~\ref{app:four-state}. ChatGPT was also used to assist in checking the correspondence between the Babujian--Flume off-shell Bethe Ansatz approach and the Schechtman--Varchenko formulation used in Appendix~\ref{app:off-shell}, and to improve the presentation of this construction. It was also used to assist with polishing the manuscript. All AI-assisted calculations, checks, suggestions, and text were independently reviewed and verified by the authors. The authors take full responsibility for the content, results, and conclusions of this work.

\begin{appendix}
\numberwithin{equation}{section}

\section{Root and weight bookkeeping}
\label{app:root-weights}
We use standard $A_3$ root and weight conventions~\cite{humphreys1972representation}. The auxiliary algebra is $\mathfrak{sl}(4,\mathbb C)$, with basis labels $a=0,1,2,3$. Using the standard weight vectors $\mathbf e_0,\mathbf e_1,\mathbf e_2,\mathbf e_3$, we choose the simple roots
\begin{equation}
 \alpha_1=\mathbf e_0-\mathbf e_1, \qquad \alpha_2=\mathbf e_1-\mathbf e_2, \qquad \alpha_3=\mathbf e_2-\mathbf e_3,
 \label{eq:app-simple-roots}
\end{equation}
so that the Cartan matrix is
\begin{equation}
 \bigl(\alpha_r,\alpha_s\bigr) =
 \begin{pmatrix}
 2&-1&0\\
 -1&2&-1\\
 0&-1&2
 \end{pmatrix}_{rs}.
 \label{eq:app-cartan-matrix}
\end{equation}

We define the fundamental weights by
\begin{equation}
 \bigl(\varpi^{[r]},\alpha_s\bigr)=\delta_{rs}, \qquad r,s=1,2,3,
 \end{equation}
and the Weyl vector by
\begin{equation}
 \rho=\varpi^{[1]}+\varpi^{[2]}+\varpi^{[3]}, \qquad (\alpha_r,\rho)=1.
 \label{eq:app-weyl-vector}
\end{equation}
The inverse Cartan matrix gives
\begin{equation}
 (\varpi^{[1]},\varpi^{[1]}) =(\varpi^{[3]},\varpi^{[3]})=\frac34, \qquad (\varpi^{[1]},\rho)=(\varpi^{[3]},\rho)=\frac32.
 \label{eq:app-fundamental-inner-products}
\end{equation}

Even and odd levels carry the local highest weights $\varpi^{[1]}$ and $\varpi^{[3]}$, respectively, so the reference weight is
\begin{equation}
 \Lambda_{\mathrm{ref}} =L_e\varpi^{[1]}+L_o\varpi^{[3]}.
 \label{eq:app-reference-weight}
\end{equation}
With $N_w$, $N_u$, and $N_v$ the numbers of roots associated with $\alpha_1$, $\alpha_2$, and $\alpha_3$, define
\begin{equation}
 \eta=N_w\alpha_1+N_u\alpha_2+N_v\alpha_3.
 \label{eq:app-root-weight}
\end{equation}
The corresponding Bethe vector has weight
\begin{equation}
 \mu=\Lambda_{\mathrm{ref}}-\eta.
 \label{eq:app-weight-vector}
\end{equation}
The first root number $N_w$ is fixed by Eq.~\eqref{eq:stationary-first-root-count}, while $N_u$ and $N_v$ determine, together with $N_w$, the residual color labels through Eq.~\eqref{eq:stationary-root-counting}. For a color-highest-weight solution, $p$ and $q$ must be nonnegative, and the allowed root numbers are further restricted by the requirement that the corresponding weight occurs in the many-body Hilbert space of the chosen parity sector.

The color block of the $\mathfrak{sl}(4)$ generators is transposed relative to the physical color generators. Therefore these labels are conjugate to the physical $\mathrm{SU}(3)$ labels,
\begin{equation}
 (p,q)_{\mathrm{here}}=(q,p)_{\mathrm{phys}},
 \label{eq:app-conjugate-labels}
\end{equation}
and the quadratic Casimir of Eq.~\eqref{eq:model-su3-casimir-eigenvalue} is symmetric under this exchange. For one odd site and no roots, $(p,q)=(0,1)$ in the present convention, while the corresponding physical representation has labels $(1,0)$.
For this one-site example, adding one root of each family gives $(p,q)=(0,0)$ and reaches the fully occupied local singlet.

We order the auxiliary basis as $(0,1,2,3)$, with the physical color block corresponding to $(1,2,3)$. The simple-root lowering operators are
\begin{equation}
 f_1=E_{10}, \qquad f_2=E_{21}, \qquad f_3=E_{32}.
 \label{eq:app-lowering-generators}
\end{equation}
Their successive action generates the following sequences of local weights:
\begin{align}
 \mathbf 4: &\quad \varpi^{[1]},\quad \varpi^{[1]}-\alpha_1,\quad \varpi^{[1]}-\alpha_1-\alpha_2,\quad
 \varpi^{[1]}-\alpha_1-\alpha_2-\alpha_3,
 \label{eq:app-fundamental-string}\\
 \overline{\mathbf 4}: &\quad \varpi^{[3]},\quad \varpi^{[3]}-\alpha_3,\quad \varpi^{[3]}-\alpha_3-\alpha_2,\quad \varpi^{[3]}-\alpha_3-\alpha_2-\alpha_1.
 \label{eq:app-antifundamental-string}
\end{align}
On an even level, $f_1$ creates the allowed pair from the empty state. On an odd level, the chain begins with $f_3$ acting on the chosen blocked state and ends at the fully occupied state. The intermediate steps change the color weight but preserve the local parity.

\section{Two-site invariants, scalar shift, and energy}
\label{app:energy}

\subsection{Fermionic evaluation of the two-site invariants}
\label{subsec:app-omega}

In this subsection, we evaluate the two-site invariants $\Omega_{jk}$
in the fermionic realization. Our aim is twofold: to establish the
value of the local quadratic Casimir $\Omega_{jj}$ and to derive the
operator identity~\eqref{eq:model-omega-identity} relating the sum of
the two-site invariants to the pairing interaction $V$.

\paragraph{Local fermionic identities.}

It is convenient to express the color block of
Eq.~\eqref{eq:model-su4-map} in terms of the particle--hole operators
$T^{(j)}_{\alpha\beta}$,
\begin{equation}
 E^{(j)}_{\alpha\beta}
 =-T^{(j)}_{\beta\alpha}+\delta_{\alpha\beta}m_j,\qquad
 T^{(j)}_{\alpha\beta}=c^\dagger_{j\alpha}c_{j\beta},\qquad
 m_j=\frac12N_j-\frac14\id,
 \label{eq:app-color-block}
\end{equation}
where $\sum_\alpha T^{(j)}_{\alpha\alpha}=N_j$. Since the
particle--hole operators conserve the occupation $N_j$ of level $j$,
they commute with both $m_j$ and $E^{(j)}_{00}$.

Two local identities are needed. Using the fermionic anticommutation
relations, the diagonal products
$T^{(j)}_{\alpha\alpha}T^{(j)}_{\alpha\alpha}$ reduce to $n_{j\alpha}$,
while the off-diagonal products
$T^{(j)}_{\beta\alpha}T^{(j)}_{\alpha\beta}$ reduce to
$n_{j\beta}(1-n_{j\alpha})$. Summing over the color indices gives
\begin{equation}
 \sum_{\alpha,\beta=1}^{3}
 T^{(j)}_{\beta\alpha}T^{(j)}_{\alpha\beta}
 =3N_j-2\binom{N_j}{2}.
 \label{eq:app-local-TT}
\end{equation}
Similarly, the operator
$P_{j\alpha}P^\dagger_{j\alpha}=(1-n_{j\beta})(1-n_{j\gamma})$,
where $\{\alpha,\beta,\gamma\}=\{1,2,3\}$, projects onto states in
which both color states required for pair creation in channel
$\alpha$ are empty. Summing over the three pairing channels therefore
counts the number of ways of choosing two unoccupied color states on
level $j$,
\begin{equation}
 \sum_{\alpha=1}^{3}P_{j\alpha}P^\dagger_{j\alpha}
 =\binom{3-N_j}{2}.
 \label{eq:app-local-holes}
\end{equation}

\paragraph{Local quadratic Casimir.}

Using Eqs.~\eqref{eq:app-color-block} and \eqref{eq:app-local-TT},
we combine the color particle--hole block with the diagonal
contribution,
\begin{align}
 &\sum_{\alpha,\beta=1}^{3}
 E^{(j)}_{\alpha\beta}E^{(j)}_{\beta\alpha}
 +\left(E^{(j)}_{00}\right)^2
 \nonumber\\
 &\qquad =
 3N_j-2\binom{N_j}{2}-2m_jN_j
 +3m_j^2+\left(E^{(j)}_{00}\right)^2
 \nonumber\\
 &\qquad =-N_j^2+3N_j+\frac34.
 \label{eq:app-local-diagonal-ph}
\end{align}
The remaining terms involve pair creation and annihilation. By
Eqs.~\eqref{eq:model-diagonal} and \eqref{eq:app-local-holes}, their
contribution is
\begin{equation}
 \sum_{\alpha=1}^{3}
 \left(E^{(j)}_{\alpha0}E^{(j)}_{0\alpha}
      +E^{(j)}_{0\alpha}E^{(j)}_{\alpha0}\right)
 =\binom{N_j}{2}+\binom{3-N_j}{2}.
 \label{eq:app-local-pair-casimir}
\end{equation}
The two binomial coefficients count, respectively, the occupied and
unoccupied pairs of color states on level $j$.

Adding Eqs.~\eqref{eq:app-local-diagonal-ph} and
\eqref{eq:app-local-pair-casimir}, we find that the dependence on
$N_j$ cancels identically, leaving
\begin{equation}
 \Omega_{jj}=\frac{15}{4}\id.
 \label{eq:app-local-casimir}
\end{equation}
Thus, the local quadratic Casimir takes the same value throughout the
eight-dimensional local Fock space, in agreement with the equality of
the quadratic Casimirs of the fundamental and antifundamental
representations, $\mathbf 4$ and $\overline{\mathbf 4}$.

\paragraph{Two-site invariants and the pairing interaction.}

For distinct levels $j\ne k$, we decompose the invariant into three
contributions,
\begin{equation}
 \Omega_{jk}
 =\Omega^{\rm pair}_{jk}
 +\Omega^{\rm col}_{jk}
 +E^{(j)}_{00}E^{(k)}_{00},
 \label{eq:app-omega-split}
\end{equation}
corresponding to pair transfer, color particle--hole processes, and
the diagonal particle-number contribution, respectively.

Since the generators acting on distinct levels commute, the
pair-transfer contribution can be written as
\begin{align}
 \Omega^{\rm pair}_{jk}
 &=\sum_{\alpha=1}^{3}
 \left(E^{(j)}_{\alpha0}E^{(k)}_{0\alpha}
      +E^{(j)}_{0\alpha}E^{(k)}_{\alpha0}\right)
 \nonumber\\
 &=\sum_{\alpha=1}^{3}
 \left(P^\dagger_{j\alpha}P_{k\alpha}
      +P^\dagger_{k\alpha}P_{j\alpha}\right).
 \label{eq:app-pair-transfer}
\end{align}
The first term transfers a pair from level $k$ to level $j$ within
channel $\alpha$, while the second describes the reverse process.

The color particle--hole contribution follows directly from
Eq.~\eqref{eq:app-color-block},
\begin{equation}
 \Omega^{\rm col}_{jk}
 =\sum_{\alpha,\beta=1}^{3}
 T^{(j)}_{\beta\alpha}T^{(k)}_{\alpha\beta}
 -m_jN_k-m_kN_j+3m_jm_k.
 \label{eq:app-color-two-site}
\end{equation}

We now sum each of the three contributions over all ordered pairs of
distinct levels. Our strategy is to separate the terms involving
global operators from those depending on individual level
occupations, and to show that the dependence on individual levels
cancels, leaving only global quantities.

The sum of the pair-transfer terms is directly related to the pairing
interaction $V$. Since the sum excludes the diagonal terms with $j=k$,
Eqs.~\eqref{eq:model-interaction-expanded} and \eqref{eq:model-diagonal}
give
\begin{equation}
 \sum_{j\ne k}\Omega^{\rm pair}_{jk}
 =2V-2\sum_{j=1}^{L}\binom{N_j}{2}.
 \label{eq:app-pair-sum}
\end{equation}

To evaluate the color contribution, we introduce the global
particle--hole operators $T_{\alpha\beta}=\sum_j T^{(j)}_{\alpha\beta}$.
Their quadratic combination is related to the global $\mathrm{SU}(3)$
Casimir through Eq.~\eqref{eq:model-su3-generators},
\begin{equation}
 \sum_{\alpha,\beta=1}^{3}T_{\beta\alpha}T_{\alpha\beta}
 =C_2^{\mathrm{SU}(3)}+\frac{N^2}{3}.
 \label{eq:app-global-TT}
\end{equation}
Subtracting the local contributions with $j=k$ using
Eq.~\eqref{eq:app-local-TT}, and introducing
$M=\sum_j m_j=\frac12N-\frac14L$, we obtain
\begin{align}
 \sum_{j\ne k}\Omega^{\rm col}_{jk}
 &=C_2^{\mathrm{SU}(3)}+\frac{N^2}{3}
 -\sum_{j=1}^{L}
 \left[3N_j-2\binom{N_j}{2}\right]
 \nonumber\\
 &\quad -2MN+3M^2
 +2\sum_{j=1}^{L}m_jN_j
 -3\sum_{j=1}^{L}m_j^2.
 \label{eq:app-color-sum}
\end{align}

Finally, the sum of the diagonal contributions can be expressed in
terms of the square of the global operator $\sum_j E^{(j)}_{00}$, with
the local squares subtracted. Using Eq.~\eqref{eq:model-local-h}, we
have $\sum_jE^{(j)}_{00}=-\frac12\big(N-\frac32L\big)$, and hence
\begin{equation}
 \sum_{j\ne k}E^{(j)}_{00}E^{(k)}_{00}
 =\frac14\left(N-\frac32L\right)^2
 -\sum_{j=1}^{L}\left(E^{(j)}_{00}\right)^2.
 \label{eq:app-E00-sum}
\end{equation}

Combining Eqs.~\eqref{eq:app-pair-sum}, \eqref{eq:app-color-sum}, and
\eqref{eq:app-E00-sum}, we observe that the terms proportional to
$\binom{N_j}{2}$ cancel between the pair-transfer and color
contributions. This cancellation relies on the inclusion of the
diagonal terms in the definition of $V$. The remaining terms
involving individual levels are
\begin{align}
 &\sum_{j=1}^{L}
 \left[2m_jN_j-3N_j-3m_j^2
       -\left(E^{(j)}_{00}\right)^2\right]
 \nonumber\\
 &\qquad =
 \sum_{j=1}^{L}\left(-2N_j-\frac34\right)
 =-2N-\frac{3L}{4}.
 \label{eq:app-level-terms}
\end{align}
In particular, all terms quadratic in the local occupations $N_j$
cancel, and the remaining linear terms combine into the total particle
number $N$. The global particle-number contributions, on the other
hand, combine into a perfect square,
\begin{equation}
 \frac{N^2}{3}-2MN+3M^2
 +\frac14\left(N-\frac32L\right)^2
 =\frac{(2N-3L)^2}{12}.
 \label{eq:app-global-terms}
\end{equation}

Collecting all contributions, we arrive at
\begin{align}
 \sum_{j\ne k}\Omega_{jk}
 &=2V+C_2^{\mathrm{SU}(3)}
 +\frac{(2N-3L)^2}{12}-2N-\frac{3L}{4}
 \nonumber\\
 &=2V+C_{\rm op},
\end{align}
which establishes Eq.~\eqref{eq:model-omega-identity}, with
$C_{\rm op}$ given by Eq.~\eqref{eq:model-Cop}. Although the
individual two-site invariants involve both local occupations and
color particle--hole operators, their sum differs from the physical
pairing interaction only by an operator depending on the global
conserved quantities $N$ and $C_2^{\mathrm{SU}(3)}$.

\subsection{Scalar shift from the Bethe data}
\label{subsec:app-scalar-shift}

The preceding subsection established the operator identity relating
the two-site invariants to the physical pairing interaction. Within a
fixed $(N,\lambda)$ sector, the operator $C_{\rm op}$ reduces to the
scalar $2D_{N,\lambda}$ given in Eq.~\eqref{eq:model-D-sector}. We now
derive this scalar independently from the Bethe data, thereby
providing a consistency check of the fermionic derivation.

For an on-shell Bethe vector, the residue eigenvalue is
\begin{equation}
 r_j =B\Lambda_j(h) -\frac{1}{\nu}\sum_{k\ne j} \frac{(\Lambda_j,\Lambda_k)}{\epsilon_j-\epsilon_k}
 +\frac{1}{\nu}\sum_\ell \frac{(\alpha_{c(\ell)},\Lambda_j)}{\epsilon_j-t_\ell}.
 \label{eq:app-on-shell-residue}
\end{equation}
We multiply by $\epsilon_j$ and sum over $j$, pairing the terms with indices $j$ and $k$ through Eq.~\eqref{eq:model-weighted-denominator-identity} and using
\begin{equation}
 \frac{\epsilon_j}{\epsilon_j-t_\ell} =1+\frac{t_\ell}{\epsilon_j-t_\ell}
 \label{eq:app-energy-fraction}
\end{equation}
for each root. It is useful to write the root equations in the uniform form
\begin{equation}
 -\nu B\alpha_{c(\ell)}(h) +\sum_j\frac{(\alpha_{c(\ell)},\Lambda_j)}{t_\ell-\epsilon_j}
 -\sum_{m\ne\ell} \frac{(\alpha_{c(\ell)},\alpha_{c(m)})}{t_\ell-t_m}=0.
 \label{eq:app-uniform-root-equation}
\end{equation}
Multiplying by $t_\ell$ and summing over all roots converts the remaining site and root sums into
\begin{equation}
 \frac{1}{\nu} \left[ (\eta,\Lambda_{\mathrm{ref}}) +2\nu B\sum_{a=1}^{N_w}w_a -\left\{
 \frac12(\eta,\eta)-(\eta,\rho) \right\} \right].
 \label{eq:app-root-sum}
\end{equation}

The scalar combination left by this weighted sum is
\begin{equation}
 \mathcal D =\sum_{j<k}(\Lambda_j,\Lambda_k) -(\Lambda_{\mathrm{ref}},\eta) +\frac12(\eta,\eta)- (\eta,\rho).
 \label{eq:app-D-combination}
\end{equation}
Using the Cartan matrix gives
\begin{equation}
 \frac12(\eta,\eta)-(\eta,\rho) =N_w(N_w-1)+N_u(N_u-1)+N_v(N_v-1) -N_u(N_w+N_v),
 \label{eq:app-D-roots}
\end{equation}
and
\begin{equation}
 (\Lambda_{\mathrm{ref}},\eta)=L_eN_w+L_oN_v.
 \label{eq:app-D-sites}
\end{equation}
Using Eq.~\eqref{eq:app-fundamental-inner-products}, we find
\begin{equation}
 \mathcal D =\frac12\left[(\mu,\mu+2\rho)-\frac{15}{4}L\right],
 \label{eq:app-D-weight}
\end{equation}
and restricting the weight to the residual color algebra gives
\begin{equation}
 \mathcal D =\frac12C_2^{\mathrm{SU}(3)}(\lambda) +\frac16\left(N-\frac32L\right)^2 -N-\frac{3L}{8}
 =D_{N,\lambda}.
 \label{eq:app-D-final}
\end{equation}

Combining the root sum with the weighted residue gives
\begin{equation}
 \sum_j\epsilon_jr_j =B\sum_j\epsilon_j\Lambda_j(h) +2B\sum_{a=1}^{N_w}w_a -\frac{D_{N,\lambda}}{\nu}.
 \label{eq:app-weighted-residues}
\end{equation}
The last term cancels the scalar contribution in the relation between the Gaudin and physical Hamiltonians. Since $\Lambda_j(h)+3/2$ is zero on an even reference state and one on an odd reference state, the remaining energy is that of Eq.~\eqref{eq:stationary-energy-roots}.

\section{Current algebra and residue commutativity}
\label{app:current-algebra}

The current algebra follows directly from the local relation in Eq.~\eqref{eq:model-gl4} and the definition of the rational current in Eq.~\eqref{eq:model-rational-current}. With the partial-fraction identity
\begin{equation}
 \frac{1}{(u-\epsilon_j)(v-\epsilon_j)} =\frac{1}{u-v} \left(\frac{1}{v-\epsilon_j}-\frac{1}{u-\epsilon_j}\right),
 \label{eq:app-partial-fraction}
\end{equation}
one obtains Eq.~\eqref{eq:model-current-algebra}. The constant twist is not part of this untwisted algebra. It enters the quadratic invariant through the full Lax operator.

For distinct levels, the invariance of the two-site tensor in Eq.~\eqref{eq:model-diagonal-invariance} cancels the terms linear in the twist in the commutator of two residues. The remaining terms involve three distinct sites and reduce to
\begin{equation}
 [\Omega_{ij},\Omega_{ik}+\Omega_{jk}]=0,
 \label{eq:app-quadratic-cancellation}
\end{equation}
which is the rational Gaudin cancellation. This gives Eq.~\eqref{eq:model-residue-commutativity}, and, since the double-pole coefficient in the expansion of $\tau_2(u;B)$ is a scalar, the pole expansion also gives Eq.~\eqref{eq:model-tau-commutativity}.

\section{The off-shell Bethe vector and the Babujian--Flume construction}
\label{app:off-shell}

The time-dependent solution uses an off-shell Bethe vector for the $A_3$ root system. The local representation is $\mathbf 4$ on even levels and $\overline{\mathbf 4}$ on odd levels. We write the construction explicitly in these representations and then derive the off-shell identity used in the contour integral.

For the three root families, let
\begin{equation}
F_r(t)=\sum_{j=1}^{L}\frac{f_r^{(j)}}{t-\epsilon_j},\qquad f_1=E_{10},\quad f_2=E_{21},\quad f_3=E_{32},
\end{equation}
where $w$, $u$, and $v$ denote roots of families $1$, $2$, and $3$, respectively. The roots are independent variables in the off-shell construction.

Let $\Phi_0=\bigotimes_j\Phi_j$ be the tensor product of local highest-weight states. The local lowering chains are
\begin{align}
\mathbf 4:&\qquad \Phi_j,\quad f_1^{(j)}\Phi_j,\quad f_2^{(j)}f_1^{(j)}\Phi_j,\quad f_3^{(j)}f_2^{(j)}f_1^{(j)}\Phi_j,\\
\overline{\mathbf 4}:&\qquad \Phi_j,\quad f_3^{(j)}\Phi_j,\quad f_2^{(j)}f_3^{(j)}\Phi_j,\quad f_1^{(j)}f_2^{(j)}f_3^{(j)}\Phi_j.
\end{align}
Thus, the allowed ordered lists on an even level are $\varnothing$, $(w)$, $(u,w)$, and $(v,u,w)$, while those on an odd level are $\varnothing$, $(v)$, $(u,v)$, and $(w,u,v)$. The rightmost generator acts first.

For an ordered partition $I=(I_1,\ldots,I_L)$ of the root labels, let $F_{I_j}$ denote the ordered product of lowering generators on level $j$, and let $W_{I_j}(\epsilon_j)$ be the chain weight defined in Eq.~\eqref{eq:td-local-weight}. The off-shell Bethe vector is
\begin{equation}
\Xi_{\mathrm{SV}}(\vect t;\vect\epsilon)=\sum_I\left[\prod_{j=1}^{L}W_{I_j}(\epsilon_j)\right]\bigotimes_{j=1}^{L}\left(F_{I_j}\Phi_j\right).
\label{eq:app-os-SV-vector}
\end{equation}
Only ordered partitions compatible with the local chains contribute. The nonzero local terms are
\begin{center}
\begin{tabular}{lll}
\hline
level & list $I_j$ & $W_{I_j}F_{I_j}\Phi_j$\\
\hline
even & $\varnothing$ & $\Phi_j$\\
even & $(w)$ & $\dfrac{f_1^{(j)}}{w-\epsilon_j}\Phi_j$\\[7pt]
even & $(u,w)$ & $\dfrac{f_2^{(j)}f_1^{(j)}}{(u-w)(w-\epsilon_j)}\Phi_j$\\[7pt]
even & $(v,u,w)$ & $\dfrac{f_3^{(j)}f_2^{(j)}f_1^{(j)}}{(v-u)(u-w)(w-\epsilon_j)}\Phi_j$\\[7pt]
odd & $\varnothing$ & $\Phi_j$\\
odd & $(v)$ & $\dfrac{f_3^{(j)}}{v-\epsilon_j}\Phi_j$\\[7pt]
odd & $(u,v)$ & $\dfrac{f_2^{(j)}f_3^{(j)}}{(u-v)(v-\epsilon_j)}\Phi_j$\\[7pt]
odd & $(w,u,v)$ & $\dfrac{f_1^{(j)}f_2^{(j)}f_3^{(j)}}{(w-u)(u-v)(v-\epsilon_j)}\Phi_j$\\[7pt]
\hline
\end{tabular}
\end{center}

The vectors $U_{j\ell}$ collect the terms in which the root $t_\ell$ is assigned to level $j$:
\begin{equation}
U_{j\ell}=\sum_{I:\,\ell\in I_j}\left[\prod_{k=1}^{L}W_{I_k}(\epsilon_k)\right]\bigotimes_{k=1}^{L}\left(F_{I_k}\Phi_k\right).
\label{eq:app-os-U}
\end{equation}
The label $\ell$ may occur anywhere in $I_j$, not only at its end. Since every root is assigned to exactly one level, $\sum_jU_{j\ell}=\Xi_{\mathrm{SV}}$.

\subsection{The Babujian--Flume recursion}
\label{subsec:os-recursion}

The ordered-partition vector can be generated recursively. Fix a local list $I'_j=(i_1,\ldots,i_m)$ and insert a new root $t_N$ in every possible position. If $I'_j\oplus_sN$ denotes insertion in slot $s$, the chain weights obey
\begin{equation}
\begin{split}
\sum_{s=0}^{m}W_{I'_j\oplus_sN}F_{I'_j\oplus_sN}=W_{I'_j}\Bigg[&\frac{F_{I'_j}f_{c(N)}}{t_N-\epsilon_j}+\sum_{p=1}^{m}\frac{f_{c(i_1)}\cdots f_{c(i_{p-1})}[f_{c(N)},f_{c(i_p)}]f_{c(i_{p+1})}\cdots f_{c(i_m)}}{t_N-t_{i_p}}\Bigg].
\end{split}
\label{eq:app-os-insertion}
\end{equation}
Here slot $0$ is the position before $i_1$, and slot $m$ is the position after $i_m$; the rightmost generator acts first. The identity follows from
\begin{equation}
\frac{y_{s-1}-y_s}{(y_{s-1}-t_N)(t_N-y_s)}=\frac{1}{t_N-y_s}-\frac{1}{t_N-y_{s-1}},
\end{equation}
with $y_{s-1}=t_{i_s}$ for $s=1,\ldots,m$ and $y_m=\epsilon_j$. The terms with $s\geq1$ telescope against the slot-$0$ term, which carries the single factor $1/(t_N-y_0)$, and the difference between two adjacent ordered products gives the commutator in Eq.~\eqref{eq:app-os-insertion}.

Let $\mathcal X_{N-1}$ be the operator-valued ordered-partition sum for the first $N-1$ roots. Summing Eq.~\eqref{eq:app-os-insertion} over all levels and all ordered partitions gives
\begin{equation}
\Xi_N=\mathcal X_{N-1}F_{c(N)}(t_N)\Phi_0+\sum_{i=1}^{N-1}\frac{\mathcal X_{N-1}^{[i]}}{t_N-t_i}\Phi_0,
\label{eq:app-os-recursion}
\end{equation}
where $\mathcal X_{N-1}^{[i]}$ is obtained by replacing the generator associated with $t_i$ by $[f_{c(N)},f_{c(i)}]$. This is the Babujian--Flume recursion~\cite{Babujian1994}. Since $\Xi_0=\Phi_0$ and Eq.~\eqref{eq:app-os-recursion} determines $\Xi_N$ from $\Xi_{N-1}$, induction on the number of roots identifies the ordered-partition vector with the vector generated by that recursion.

The correction is zero for equal root families and for the nonadjacent pair $(1,3)$, since $[f_r,f_r]=0$ and $[f_1,f_3]=0$. For adjacent families it produces the composite generators
\begin{equation}
[f_2,f_1]=E_{20},\qquad [f_3,f_2]=E_{31},\qquad [f_3,[f_2,f_1]]=E_{30}.
\end{equation}
These are exactly the operators needed for the local chains of the $\mathbf 4$ and $\overline{\mathbf 4}$ representations.

For one $w$ root and one $u$ root, the only nonzero local assignment is $(u,w)$ on an even level. The resulting vector is
\begin{equation}
\Xi_{\mathrm{SV}}(w,u)=\frac{1}{u-w}\sum_{j\in\mathcal J_e}\frac{f_2^{(j)}f_1^{(j)}}{w-\epsilon_j}\Phi_0=\frac{1}{u-w}\sum_{j\in\mathcal J_e}\frac{E_{20}^{(j)}}{w-\epsilon_j}\Phi_0.
\label{eq:app-os-wu-vector}
\end{equation}
The correction term in the recursion is the ordered composite term
\begin{equation}
\frac{1}{u-w}F_{[2,1]}(w),\qquad F_{[2,1]}(t)=\sum_{j=1}^{L}\frac{[f_2,f_1]^{(j)}}{t-\epsilon_j},
\label{eq:app-os-wu-recursion}
\end{equation}
in which the remaining denominator is the one carried by the $w$ root. The factor $1/(u-w)$ is part of the chain weight and is not obtained by multiplying two independent rational currents.

\subsection{The derivative identity}
\label{subsec:os-derivative-identity}

The local weight is invariant under a common translation of all roots in $I_j$ and the level energy,
\begin{equation}
W_{I_j}(t_{i_1}+c,\ldots,t_{i_m}+c;\epsilon_j+c)=W_{I_j}(t_{i_1},\ldots,t_{i_m};\epsilon_j).
\end{equation}
Differentiating with respect to $c$ gives
\begin{equation}
\frac{\partial W_{I_j}}{\partial\epsilon_j}=-\sum_{\ell\in I_j}\frac{\partial W_{I_j}}{\partial t_\ell}.
\label{eq:app-os-translation}
\end{equation}
The operator products in Eq.~\eqref{eq:app-os-SV-vector} do not depend on the roots or level energies. Therefore,
\begin{equation}
\frac{\partial\Xi_{\mathrm{SV}}}{\partial\epsilon_j}=-\sum_{\ell=1}^{N_{\mathrm{root}}}\frac{\partial U_{j\ell}}{\partial t_\ell}.
\label{eq:app-os-vector-derivative}
\end{equation}

\subsection{Off-shell action of the Gaudin charges}
\label{subsec:os-action}

Define
\begin{equation}
\bar h_j=\frac{\partial S_{\mathrm{KZ}}}{\partial\epsilon_j}-\nu B\Lambda_j(h),\qquad \bar Q_\ell=\frac{\partial S_{\mathrm{KZ}}}{\partial t_\ell}+\nu B\alpha_{c(\ell)}(h),
\end{equation}
so that $\bar h_j$ and $\bar Q_\ell$ are the twist-free parts of $h_j^{\mathrm{dir}}$ and $Q_\ell$ of Eq.~\eqref{eq:td-h-dir}. The unnormalized two-site operator
\begin{equation}
\Delta_j=\sum_{k\neq j}\frac{\Omega_{jk}}{\epsilon_j-\epsilon_k},\qquad R_j(B)=Bh_j-\frac{1}{\nu}\Delta_j,
\end{equation}
acts on the off-shell vector as
\begin{equation}
\Delta_j\Xi_{\mathrm{SV}}=-\bar h_j\Xi_{\mathrm{SV}}-\sum_{\ell=1}^{N_{\mathrm{root}}}\bar Q_\ell U_{j\ell}.
\label{eq:app-os-A0}
\end{equation}
The proof is the standard Babujian--Flume induction. The vacuum term is obtained from $\Omega_{jk}\Phi_0=(\Lambda_j,\Lambda_k)\Phi_0$. Commuting $\Delta_j$ through a newly inserted current gives Cartan terms and terms containing a raising generator. The latter annihilate the local highest-weight states. The Cartan terms produce the site contributions to $\bar h_j$ and the root--root contributions $-(\alpha_{c(\ell)},\alpha_{c(m)})/(t_\ell-t_m)$ in $\bar Q_\ell$. For adjacent roots, the composite-generator terms combine with the correction in Eq.~\eqref{eq:app-os-recursion}; for the nonadjacent pair $(1,3)$ they vanish. This proves Eq.~\eqref{eq:app-os-A0} for the mixed $\mathbf 4$--$\overline{\mathbf 4}$ tensor product.

Adding the twist term $Bh_j$, whose eigenvalue on a term with local list $I_j$ is $\Lambda_j(h)-\allowbreak\sum_{\ell\in I_j}\alpha_{c(\ell)}(h)$, gives
\begin{equation}
R_j(B)\Xi_{\mathrm{SV}}=\frac{1}{\nu}\frac{\partial S_{\mathrm{KZ}}}{\partial\epsilon_j}\Xi_{\mathrm{SV}}+\frac{1}{\nu}\sum_{\ell=1}^{N_{\mathrm{root}}}\frac{\partial S_{\mathrm{KZ}}}{\partial t_\ell}U_{j\ell}.
\label{eq:app-os-action}
\end{equation}
On shell, the root derivatives vanish and this becomes the usual Gaudin eigenvalue equation.

\subsection{The total-derivative identity}
\label{subsec:os-total-derivative}

Let
\begin{equation}
\chi(\vect t;\vect\epsilon,B)=\exp\left[-\frac{i}{\nu}S_{\mathrm{KZ}}(\vect t;\vect\epsilon,B)\right].
\end{equation}
Combining Eqs.~\eqref{eq:app-os-vector-derivative} and \eqref{eq:app-os-action} gives
\begin{equation}
\left(i\frac{\partial}{\partial\epsilon_j}-R_j(B)\right)\left[\chi\,\Xi_{\mathrm{SV}}\right]=-i\sum_{\ell=1}^{N_{\mathrm{root}}}\frac{\partial}{\partial t_\ell}\left[\chi\,U_{j\ell}\right].
\label{eq:app-os-total-derivative}
\end{equation}
No Bethe equation has been imposed. The root residuals become total derivatives only after multiplication by the scalar factor $\chi$. Integration over an admissible cycle for which the boundary terms vanish gives the level-variable KZ equation,
\begin{equation}
\left(i\frac{\partial}{\partial\epsilon_j}-R_j(B)\right)\Psi_\Gamma(\vect\epsilon,B)=0.
\end{equation}
The same argument applied to the residual color-raising operators $\mathcal E_{\alpha_2}$ and $\mathcal E_{\alpha_3}$ shows that the integrated vector is highest weight with respect to the residual color algebra. The $\alpha_1$ raising condition is not imposed because the twist acts in that direction and leaves a non-total-derivative term.

The construction used here is the Schechtman--Varchenko ordered-partition vector together with its Babujian--Flume recursion. The general identities are standard~\cite{Schechtman1990,Varchenko,Babujian1994}; the formulas above show how they work for the three root families and for the mixed local representations $\mathbf 4$ and $\overline{\mathbf 4}$ used in this model.

\section{Choice of integration paths}
\label{app:cycles}

The integral in Eq.~\eqref{eq:td-integral} becomes a solution of the Schr\"odinger equation only when its integration paths satisfy the boundary condition used in the derivation. This appendix explains that condition. It does not assign an integration path to every possible initial state.

\subsection{Why the paths matter}

The off-shell identity gives a derivative with respect to each integration variable. For an ordinary one-variable integral, the corresponding step is
\begin{equation}
 \int_{t_a}^{t_b}\frac{\mathrm dF}{\mathrm dt}\,\mathrm dt =F(t_b)-F(t_a).
 \label{eq:app-cycle-boundary-example}
\end{equation}
The right-hand side must vanish. In the present many-variable integral,
the condition is
\begin{equation}
 \int_\Gamma\sum_{\ell=1}^{N_{\rm root}} \frac{\partial}{\partial t_\ell} \left[\chi U_{j\ell}\right] \,\mathrm dt_1\cdots\mathrm dt_{N_{\rm root}}=0
 \qquad\text{for every }j.
 \label{eq:app-cycle-boundary}
\end{equation}
Here $\chi$ and $U_{j\ell}$ are the functions defined in Sec.~\ref{subsec:td-SV-integral}. The analogous boundary terms in the
color-raising identities must vanish as well. These are the conditions meant by an admissible integration cycle.

The paths must avoid the positions $t_\ell=\epsilon_j$ and $t_\ell=t_m$ excluded in Eq.~\eqref{eq:td-configuration-space}. The first means that an integration variable reaches a single-particle level; the second means that two integration variables coincide. These positions can be poles or branch points of the integrand.

There is one additional issue. A factor such as
\begin{equation}
 (t-\epsilon_j)^\beta
 =\exp\left[\beta\log(t-\epsilon_j)\right]
 \label{eq:app-cycle-branch}
\end{equation}
requires a continuous choice of the logarithm along the path. After one counterclockwise turn around $\epsilon_j$, its value is multiplied by $e^{2\pi i\beta}$. Returning to the same point in the complex plane need not return the integrand to its original value. A closed geometric path alone does not guarantee that Eq.~\eqref{eq:app-cycle-boundary} holds. The path and the continued value of the integrand must be specified together.

For example, with two branch points, one can traverse a path around the first point, then the second, and then traverse the two paths in the opposite directions in the same order. The four branch multipliers have product one. The continued function returns to its initial value, so the integral of its total derivative has no endpoint contribution. More generally, oriented path segments can be combined so that their endpoint contributions cancel with the appropriate branch factors. In several variables this cancellation must hold on every boundary component. This is the meaning of a closed cycle with branch information; it is not an
extra term in the Hamiltonian.

\subsection{Paths extending to infinity}

Only the $w$ variables occur in the exponential factor
\begin{equation}
 \exp\left(-2iB\sum_{a=1}^{N_w}w_a\right).
 \label{eq:app-w-exponential}
\end{equation}
Writing $w_a=x_a+iy_a$ gives
\begin{equation}
 \left|e^{-2iBw_a}\right|=e^{2By_a}.
 \label{eq:app-w-damping}
\end{equation}
For $B>0$, an endpoint with $y_a\to-\infty$ is exponentially damped. Such directions can be used provided the remaining factors do not overcome the damping, and no excluded position is crossed.

The $u$ and $v$ variables have no such exponential factor. Along a fixed ray, their purely imaginary powers do not by themselves give radial decay; the rational factors in the Bethe vector must also be included. If the full integrand along an unbounded one-variable component behaves as
\begin{equation}
 |t_\ell|^{\operatorname{Re}\sigma_\ell}|\mathrm dt_\ell|,
 \label{eq:app-cycle-power}
\end{equation}
absolute convergence at infinity requires
\begin{equation}
 \operatorname{Re}\sigma_\ell<-1.
 \label{eq:app-cycle-convergence}
\end{equation}
This is a convergence test, not a replacement for the boundary condition in Eq.~\eqref{eq:app-cycle-boundary}. The functions appearing in that boundary condition must be checked separately. If several variables tend to infinity together, the corresponding joint limit must also be checked. The absence of exponential damping alone does not establish convergence or divergence.

Bounded paths with canceling endpoint terms avoid the question of decay at infinity, but they still require consistent branches. If one first defines an integral for parameter values where it converges and then continues it to the physical values, that continuation must preserve the differential identity and account for any singular parameter values. In particular, purely imaginary nonzero exponents do not guarantee that every combination
of exponents avoids exceptional values.

The construction allows paths with damped ends, bounded paths with canceling boundaries, or combinations of the two, subject to the same boundary condition. As $B$ and the level energies vary, the paths must be deformed continuously without crossing an excluded position. Different admissible choices can give different solutions. To describe a
specified preparation, their linear combination must be fixed by the initial wavefunction. That matching problem is not solved in general here. Appendix~\ref{app:four-state} instead determines the evolution in an explicit finite-dimensional sector directly from its Hamiltonian.

\section{A four-state sector from the contour integral}
\label{app:four-state}

We evaluate the contour-integral representation of Sec.~\ref{sec:time-dependent} in a four-dimensional sector containing one root from each of the three Bethe-root families. In this sector the Yang--Yang function, the off-shell Bethe vector, the integration cycles, and the asymptotic limits of the integral can all be obtained explicitly. This also gives an example in which the integration cycle corresponding to a prescribed initial state can be identified.

We take three levels with $\epsilon_1<\epsilon_2<\epsilon_3$. We use $s=i/\nu$ and $q=e^{-\pi/\nu}$, and parameterize the relative level spacing by $z=(\epsilon_2-\epsilon_1)/(\epsilon_3-\epsilon_1)$, with $0<z<1$. Complex powers are defined on the principal branch unless stated otherwise.

\subsection{The four-state sector}
\label{subsec:F-sector}

We take two red fermions, one green fermion, and one blue fermion, with levels $1$ and $2$ odd and level $3$ even,
\begin{equation}
N_R=2,\qquad N_G=N_B=1,\qquad \mathcal J_o=\{1,2\},\qquad \mathcal J_e=\{3\}.
\label{eq:F-sector}
\end{equation}
Pair transfer changes the occupation of each level by $0$ or $\pm2$. The allowed occupation patterns are $(3,1,0)$, $(1,3,0)$, and $(1,1,2)$, which give seven Fock states before imposing the color-highest-weight condition.

We order creation operators first by level and then by the colors $R,G,B$. Two color-highest-weight states are
\begin{equation}
|A\rangle=|RGB\rangle_1|R\rangle_2,\qquad |B\rangle=|R\rangle_1|RGB\rangle_2.
\label{eq:F-AB}
\end{equation}
For the occupation pattern $(1,1,2)$, the remaining five states are
\begin{equation}
\begin{aligned}
|X_1\rangle&=|R_1B_2;RG_3\rangle, & |X_2\rangle&=|R_1G_2;RB_3\rangle, & |X_3\rangle&=|B_1R_2;RG_3\rangle,\\
|X_4\rangle&=|G_1R_2;RB_3\rangle, & |X_5\rangle&=|R_1R_2;GB_3\rangle .
\end{aligned}
\label{eq:F-X}
\end{equation}
For a state $\sum_rx_r|X_r\rangle$, the conditions $Q_{RG}\Psi=Q_{GB}\Psi=0$ give $x_1+x_2=0$, $x_3+x_4=0$, and $x_2+x_4+x_5=0$. Two independent normalized combinations remain,
\begin{equation}
\begin{aligned}
|C'_1\rangle&=\frac{|X_1\rangle-|X_2\rangle+|X_3\rangle-|X_4\rangle}{2\sqrt2}+\frac{|X_5\rangle}{\sqrt2},\\
|C'_2\rangle&=\frac{|X_1\rangle-|X_2\rangle-|X_3\rangle+|X_4\rangle}{2}.
\end{aligned}
\label{eq:F-Cp}
\end{equation}
Both states have $(N_1,N_2,N_3)=(1,1,2)$ and hence the same one-body energy. Their color distributions are different; for example, $\langle C'_1|n_{1R}|C'_1\rangle=3/4$, whereas $\langle C'_2|n_{1R}|C'_2\rangle=1/2$.

Since the color generators commute with the Hamiltonian, the subspace spanned by $A$, $B$, $C'_1$, and $C'_2$ is invariant. After subtracting the common energy $\epsilon_1+\epsilon_2+2\epsilon_3$, the Hamiltonian in this basis is
\begin{equation}
H_4(t)=\operatorname{diag}\!\left(2(\epsilon_1-\epsilon_3),2(\epsilon_2-\epsilon_3),0,0\right)-\frac{V}{\nu t},
\label{eq:F-H4}
\end{equation}
where
\begin{equation}
V=\begin{pmatrix}
3&1&\sqrt2&-1\\
1&3&\sqrt2&1\\
\sqrt2&\sqrt2&1&0\\
-1&1&0&1
\end{pmatrix}.
\label{eq:F-V}
\end{equation}
The eigenvalues of $V$ are $5,3,0,0$. We prepare the normalized eigenvector with eigenvalue $5$,
\begin{equation}
\psi_{\rm in}=\frac{1}{\sqrt5}(\sqrt2,\sqrt2,1,0)^{\mathsf T}.
\label{eq:F-initial-state}
\end{equation}
At $t\to0^+$ the interaction dominates, and the corresponding solution has the form $\psi(t)=t^{5s}[\psi_{\rm in}+O(t)]$. Since $s=i/\nu$, the factor $t^{5s}$ is a phase. We denote the late-time probabilities of $A$, $B$, $C'_1$, and $C'_2$ by $P_1$, $P_2$, $P_3$, and $P_4$, respectively.

\subsection{Root content and Yang--Yang function}
\label{subsec:F-roots}

The reference state contains one fermion on each odd level, so $L_o=2$. Equation~\eqref{eq:stationary-first-root-count} gives $N_w=1$. The physical color representation is the fundamental representation. In the conjugate convention of Eq.~\eqref{eq:stationary-root-counting}, its Dynkin labels are $(p,q)=(0,1)$. The root-counting relations then give $N_w=N_u=N_v=1$. Thus this sector contains one integration variable from each nesting level.

Specializing Eq.~\eqref{eq:td-root-action} to these root numbers gives
\begin{equation}
S_{\rm root}(w,u,v;t)=\log(\epsilon_3-w)+\log(\epsilon_1-v)+\log(\epsilon_2-v)+\log(w-u)+\log(u-v)+2\nu tw.
\label{eq:F-Sroot}
\end{equation}
The stationary equations are
\begin{align}
2\nu t+\frac{1}{w-\epsilon_3}+\frac{1}{w-u}&=0,\label{eq:F-bethe-w}\\
\frac{1}{u-w}+\frac{1}{u-v}&=0,\label{eq:F-bethe-u}\\
\frac{1}{v-\epsilon_1}+\frac{1}{v-\epsilon_2}+\frac{1}{v-u}&=0.\label{eq:F-bethe-v}
\end{align}
Equation~\eqref{eq:F-bethe-u} gives $u=(v+w)/2$. Eliminating $u$ from the other two equations gives
\begin{align}
2\nu t+\frac{1}{w-\epsilon_3}+\frac{2}{w-v}&=0,\label{eq:F-bethe-red-w}\\
\frac{1}{v-\epsilon_1}+\frac{1}{v-\epsilon_2}+\frac{2}{v-w}&=0.\label{eq:F-bethe-red-v}
\end{align}
Equivalently, these equations follow from the reduced function
\begin{equation}
S_{\rm red}(w,v;t)=\log(\epsilon_3-w)+2\log(w-v)+\log(\epsilon_1-v)+\log(\epsilon_2-v)+2\nu tw,
\label{eq:F-Sred}
\end{equation}
up to an additive constant.

The stationary energy is $E=\epsilon_1+\epsilon_2+2w$. Relative to the common energy removed in Eq.~\eqref{eq:F-H4}, the corresponding eigenvalue is $2(w-\epsilon_3)$. The four solutions of Eqs.~\eqref{eq:F-bethe-red-w} and \eqref{eq:F-bethe-red-v} reproduce the four eigenvalues of $H_4(t)$.

The limiting positions of the roots are useful for choosing the integration cycles. At $t\to0^+$, a solution with both $w$ and $v$ of order $1/t$ satisfies $w=2v$ and $2\nu t+5/w=0$, and corresponds to the $V=5$ state. A second solution has only $w$ of order $1/t$, with $2\nu t+3/w=0$, and corresponds to the $V=3$ state. The remaining two solutions stay finite and correspond to the two zero eigenvalues of $V$.

At $t\to\infty$, two solutions approach $v=w=\epsilon_1$ and $v=w=\epsilon_2$. The remaining two have $w\to\epsilon_3$, while $v$ approaches one of the two solutions of
\begin{equation}
\frac{1}{v-\epsilon_1}+\frac{1}{v-\epsilon_2}+\frac{2}{v-\epsilon_3}=0.
\label{eq:F-heine}
\end{equation}
One solution lies in $(\epsilon_1,\epsilon_2)$ and the other in $(\epsilon_2,\epsilon_3)$. These four limiting configurations correspond to the four integration cycles introduced below.

\subsection{The off-shell Bethe vector}
\label{subsec:F-vector}

The scalar factor generated by the Yang--Yang function is multiplied by the off-shell Bethe vector of Sec.~\ref{subsec:td-off-shell-vector}. In the present sector the reference state is
\begin{equation}
\Phi_0=c^\dagger_{13}c^\dagger_{23}|0\rangle.
\label{eq:F-Phi0}
\end{equation}
The allowed local lowering chains are those of Appendix~\ref{app:off-shell}. With one root of each family, there are seven nonvanishing ordered partitions, one for each Fock state before the color-highest-weight projection:
\begin{align}
T_1&:\quad I_3=(v,u,w),\nonumber\\
T_{2,k}&:\quad I_3=(w),\quad I_k=(u,v),\nonumber\\
T_{3,k}&:\quad I_3=(u,w),\quad I_k=(v),\nonumber\\
T_{4,k}&:\quad I_k=(w,u,v),\qquad k=1,2.
\label{eq:F-partitions}
\end{align}
Their chain weights are
\begin{align}
W_1&=\frac{1}{(v-u)(u-w)(w-\epsilon_3)},\nonumber\\
W_{2,k}&=\frac{1}{(w-\epsilon_3)(u-v)(v-\epsilon_k)},\nonumber\\
W_{3,k}&=\frac{1}{(u-w)(w-\epsilon_3)(v-\epsilon_k)},\nonumber\\
W_{4,k}&=\frac{1}{(w-u)(u-v)(v-\epsilon_k)}.
\label{eq:F-chain-weights}
\end{align}

The $\mathcal E_{\alpha_2}$ and $\mathcal E_{\alpha_3}$ convention of Sec.~\ref{subsec:td-gaudin-family} is conjugate to the physical color-highest-weight convention because of Eq.~\eqref{eq:model-E-K-transpose}. We interchange colors $1$ and $3$ and project onto the physical color-highest-weight subspace,
\begin{equation}
\widehat\Xi(w,u,v)=-U_\sigma P_{\rm hw}\Xi_{\rm SV}(w,u,v),\qquad U_\sigma:\ c_{j1}\leftrightarrow c_{j3},\quad c_{j2}\mapsto c_{j2}.
\label{eq:F-Xihat}
\end{equation}
The relabelling commutes with $H(t)$. The components discarded by $P_{\rm hw}$ integrate to zero on admissible cycles by Eq.~\eqref{eq:td-highest-weight-total-derivative}.

In the basis $(A,B,C'_1,C'_2)$, the projected contributions are
\begin{align}
T_1&\longmapsto\left(0,0,\frac{1}{\sqrt2},0\right),\nonumber\\
T_{2,1}&\longmapsto\left(0,0,\frac{1}{2\sqrt2},-\frac12\right),\qquad T_{2,2}\longmapsto\left(0,0,\frac{1}{2\sqrt2},\frac12\right),\nonumber\\
T_{3,1}&\longmapsto\left(0,0,-\frac{1}{2\sqrt2},\frac12\right),\qquad T_{3,2}\longmapsto\left(0,0,-\frac{1}{2\sqrt2},-\frac12\right),\nonumber\\
T_{4,1}&\longmapsto(1,0,0,0),\qquad T_{4,2}\longmapsto(0,1,0,0).
\label{eq:F-projected-terms}
\end{align}

\subsection{Reduction to a two-dimensional integral}
\label{subsec:F-integral}

In this sector the logarithmic factor $B^{i\mathfrak c/\nu}$ in Eq.~\eqref{eq:td-integral} cancels the logarithmic part of the scalar phase in Eq.~\eqref{eq:td-physical-wavefunction}. The remaining site-dependent phase combines with the phase removed in Eq.~\eqref{eq:F-H4}. Up to a $t$-independent factor common to all cycles, the physical wavefunction is 
\begin{equation}
\psi_\Gamma(t)=\int_\Gamma dw\,du\,dv\,e^{2i\epsilon_3t}e^{-iS_{\rm root}(w,u,v;t)/\nu}\widehat\Xi(w,u,v).
\label{eq:F-psiGamma}
\end{equation}
Using $s=i/\nu$, the scalar root-dependent factor is
\begin{equation}
e^{-iS_{\rm root}/\nu}=e^{-2itw}(\epsilon_3-w)^{-s}(w-u)^{-s}(u-v)^{-s}(\epsilon_1-v)^{-s}(\epsilon_2-v)^{-s}.
\label{eq:F-integrand}
\end{equation}

The $u$ dependence can be integrated exactly. We take the $u$ contour from $v$ to $w$ and set $u=v+(w-v)\tau$. The required Beta integrals are
\begin{align}
\int_v^wdu\,(w-u)^{-s}(u-v)^{-s}\frac{1}{u-v}&=G(s)(w-v)^{-2s},\nonumber\\
\int_v^wdu\,(w-u)^{-s}(u-v)^{-s}\frac{1}{u-w}&=-G(s)(w-v)^{-2s},\nonumber\\
\int_v^wdu\,(w-u)^{-s}(u-v)^{-s}\frac{1}{(u-v)(w-u)}&=\frac{2G(s)}{w-v}(w-v)^{-2s},
\label{eq:F-ubetas}
\end{align}
where $G(s)=\Gamma(1-s)\Gamma(-s)/\Gamma(1-2s)$. Applying these integrals to the seven terms gives
\begin{equation}
\int_v^wdu\,(w-u)^{-s}(u-v)^{-s}\widehat\Xi(w,u,v)=G(s)(w-v)^{-2s}\mathcal X(w,v),
\label{eq:F-ureduction}
\end{equation}
with
\begin{equation}
\mathcal X(w,v)=
\begin{pmatrix}
\dfrac{2}{(w-v)(v-\epsilon_1)}\\[8pt]
\dfrac{2}{(w-v)(v-\epsilon_2)}\\[8pt]
\dfrac{1}{\sqrt2(w-\epsilon_3)}\left[\dfrac{2}{w-v}+\dfrac{1}{v-\epsilon_1}+\dfrac{1}{v-\epsilon_2}\right]\\[10pt]
\dfrac{\epsilon_2-\epsilon_1}{(w-\epsilon_3)(v-\epsilon_1)(v-\epsilon_2)}
\end{pmatrix}.
\label{eq:F-Xvec}
\end{equation}
Thus $\psi_\Gamma(t)=G(s)I_\Gamma(t)$, where
\begin{equation}
I_\Gamma(t)=\int_\Gamma dw\,dv\,e^{-2it(w-\epsilon_3)}(\epsilon_3-w)^{-s}(w-v)^{-2s}(\epsilon_1-v)^{-s}(\epsilon_2-v)^{-s}\mathcal X(w,v).
\label{eq:F-Ireduced}
\end{equation}
The factor $(w-v)^{-2s}$ agrees with the term $2\log(w-v)$ in Eq.~\eqref{eq:F-Sred}. The exact $u$ integration gives the same reduced root dependence as eliminating $u$ from the stationary equations.

\subsection{Integration cycles}
\label{subsec:F-cycles}

The off-shell identity of Eq.~\eqref{eq:td-total-derivative} implies that the integral solves the compatible differential equations when the boundary terms vanish. We first define the cycles for $\operatorname{Re}s<-1$, where the endpoint integrals converge and the boundary terms vanish. The resulting expressions are meromorphic in $s$ and are then analytically continued to the physical value $s=i/\nu$.

For $t>0$, the factor $e^{-2itw}$ decays when $\operatorname{Im}w\to-\infty$. We choose
\begin{align}
\Gamma_A&:\quad v\in\epsilon_1-i\mathbb R_+,\qquad w\in v-i\mathbb R_+,\nonumber\\
\Gamma_B&:\quad v\in\epsilon_2-i\mathbb R_+,\qquad w\in v-i\mathbb R_+,\nonumber\\
\Gamma_C&:\quad w\in\epsilon_3-i\mathbb R_+,\qquad v\in[\epsilon_1,\epsilon_2],\nonumber\\
\Gamma_{\widetilde C}&:\quad w\in\epsilon_3-i\mathbb R_+,\qquad v\in[\epsilon_2,w].
\label{eq:F-cycles}
\end{align}
Before the $u$ integration, each cycle also contains $u\in[v,w]$. The principal branches are used on $\Gamma_A$, $\Gamma_B$, and $\Gamma_{\widetilde C}$. On $\Gamma_C$ we take $\arg(\epsilon_1-v)=\pi$ along $(\epsilon_1,\epsilon_2)$.

The four cycles are associated with the four weak-coupling root configurations described above. The first two approach $v=w=\epsilon_1$ and $v=w=\epsilon_2$. On the last two, $w$ approaches $\epsilon_3$ while $v$ remains in one of the two intervals separated by $\epsilon_2$.

\subsection{Late-time asymptotics}
\label{subsec:F-late}

On $\Gamma_A$ we set $v=\epsilon_1-iy$ and $w=v-iy'$, with $y,y'>0$. The exponential factor is $e^{-2t(y+y')}$, so the leading contribution at large $t$ comes from $y,y'=O(t^{-1})$. The first component of $\mathcal X$ is then the leading component. Using the standard Gamma integral gives
\begin{equation}
I_{\Gamma_A}(t)=a_A(2t)^{3s}e^{2i(\epsilon_3-\epsilon_1)t}\left[|A\rangle+O(t^{-1})\right],
\label{eq:F-asympA}
\end{equation}
where
\begin{equation}
a_A=2e^{i\pi s/2}\Gamma(-s)\Gamma(-2s)(\epsilon_3-\epsilon_1)^{-s}(\epsilon_2-\epsilon_1)^{-s}.
\label{eq:F-aA}
\end{equation}
The same calculation at the endpoint $\epsilon_2$ gives
\begin{equation}
I_{\Gamma_B}(t)=a_B(2t)^{3s}e^{2i(\epsilon_3-\epsilon_2)t}\left[|B\rangle+O(t^{-1})\right],
\label{eq:F-asympB}
\end{equation}
with
\begin{equation}
a_B=2e^{-i\pi s/2}\Gamma(-s)\Gamma(-2s)(\epsilon_3-\epsilon_2)^{-s}(\epsilon_2-\epsilon_1)^{-s}.
\label{eq:F-aB}
\end{equation}
The relative branch factor between $a_A$ and $a_B$ determines the ratio of the final probabilities of $A$ and $B$.

For $\Gamma_C$ and $\Gamma_{\widetilde C}$, the endpoint of the $w$ contour is $\epsilon_3$. The last two components of $\mathcal X$ contain an additional pole at this endpoint and give the leading terms,
\begin{equation}
I_\Gamma(t)=e^{-i\pi s/2}\Gamma(-s)(2t)^s\left[g_\Gamma+O(t^{-1})\right],\qquad \Gamma=\Gamma_C,\Gamma_{\widetilde C},
\label{eq:F-asympC}
\end{equation}
where
\begin{equation}
g_\Gamma=\int_\gamma dv\,(\epsilon_3-v)^{-2s}(\epsilon_1-v)^{-s}(\epsilon_2-v)^{-s}\mathcal X_C(v),
\label{eq:F-gGamma}
\end{equation}
and
\begin{equation}
\mathcal X_C(v)=\frac{1}{\sqrt2}\left[\frac{2}{\epsilon_3-v}+\frac{1}{v-\epsilon_1}+\frac{1}{v-\epsilon_2}\right]|C'_1\rangle+\frac{\epsilon_2-\epsilon_1}{(v-\epsilon_1)(v-\epsilon_2)}|C'_2\rangle.
\label{eq:F-XC}
\end{equation}
Here $\gamma=[\epsilon_1,\epsilon_2]$ for $\Gamma_C$ and $\gamma=[\epsilon_2,\epsilon_3]$ for $\Gamma_{\widetilde C}$. Thus $\Gamma_A$ and $\Gamma_B$ approach the two nondegenerate asymptotic states, while $\Gamma_C$ and $\Gamma_{\widetilde C}$ span the degenerate $(C'_1,C'_2)$ subspace.

\subsection{The degenerate subspace}
\label{subsec:F-degenerate}

The vector $g_C$ can be evaluated in closed form. Setting $v=\epsilon_1+(\epsilon_2-\epsilon_1)\tau$ reduces the two components to Euler integrals. With $F={}_2F_1$, the result is
\begin{align}
g_C=\kappa_C\big[&2\sqrt2\,z\,B(1-s,1-s)F(1+2s,1-s;2-2s;z)|C'_1\rangle\nonumber\\
&-2B(-s,1-s)F(2s,-s;-2s;z)|C'_2\rangle\big],
\label{eq:F-gC}
\end{align}
where $\kappa_C=e^{-i\pi s}z^{-2s}(\epsilon_3-\epsilon_1)^{-4s}$.

The compatible level equation implies that the norm of $g_C$ is independent of $z$. Evaluating it at $z\to0^+$ gives
\begin{equation}
\|g_C\|=2q^{-1}|B(-s,1-s)|.
\label{eq:F-normgC}
\end{equation}
Equivalently,
\begin{equation}
|F(2s,-s;-2s;z)|^2+\frac{2z^2}{\nu^2+4}|F(1+2s,1-s;2-2s;z)|^2=1.
\label{eq:F-unitarity}
\end{equation}

The second vector $g_{\widetilde C}$ is obtained in the same way from the interval $[\epsilon_2,\epsilon_3]$. We only require its determinant with $g_C$. The compatible level equation implies that $|\det(g_C,g_{\widetilde C})|$ is independent of $z$. Evaluating it at $z\to0^+$ gives
\begin{equation}
|\det(g_C,g_{\widetilde C})|=\|g_C\|\,2\sqrt2\,q^{-2}|B(1-2s,-2s)|.
\label{eq:F-wronskian}
\end{equation}

\subsection{Strong-coupling asymptotics}
\label{subsec:F-strong}

We next evaluate the same contour solutions at $t\to0^+$. The component proportional to the prepared state comes from the region in which both $w$ and $v$ scale as $1/t$. We set $w=W/t$ and $v=V/t$ and keep $W,V$ fixed. The finite level energies then drop out of the leading integrand. Setting $V=W\tau$ separates the integral into a Beta integral in $\tau$ and a Gamma integral in $W$.

For $\Gamma_A$, $\Gamma_B$, and $\Gamma_{\widetilde C}$, the leading term is
\begin{equation}
I_\Gamma(t)=\mu_5t^{5s}\left[\phi_5+O(t)\right]+O(t^{3s})+O(1),
\label{eq:F-strong-asymptotic}
\end{equation}
where
\begin{equation}
\mu_5=2^{5s}e^{-i\pi s/2}B(1-2s,-2s)\Gamma(-5s),\qquad \phi_5=(4,4,2\sqrt2,0)^{\mathsf T}=2\sqrt{10}\,\psi_{\rm in}.
\label{eq:F-mu5}
\end{equation}
For $\Gamma_C$, the variable $v$ remains on the finite interval $[\epsilon_1,\epsilon_2]$, so the region with both roots of order $1/t$ is absent. It has no $t^{5s}\psi_{\rm in}$ component. Writing the coefficient of the leading component as $m_\Gamma\mu_5$ gives
\begin{equation}
m_{\Gamma_A}=m_{\Gamma_B}=m_{\Gamma_{\widetilde C}}=1,\qquad m_{\Gamma_C}=0.
\label{eq:F-mGamma}
\end{equation}
The other small-$t$ regions produce the powers $t^{3s}$ and $t^0$, corresponding to the $V=3$ and $V=0$ eigenspaces. Since $V$ is Hermitian, these components are orthogonal to $\psi_{\rm in}$ and do not contribute to the matching below.

\subsection{Transition probabilities}
\label{subsec:F-matching}

For real $\nu$, the Hamiltonian $H_4(t)$ is Hermitian. The inner product of any two solutions is independent of $t$. Let $\psi(t)$ denote the solution prepared in $\psi_{\rm in}$. Comparing the small-$t$ behavior of $\psi$ with the contour solutions gives
\begin{equation}
\langle I_\Gamma,\psi\rangle=2\sqrt{10}\,m_\Gamma\overline{\mu_5},
\label{eq:F-pairing}
\end{equation}
where the inner product is antilinear in its first argument.

At late times we write $\psi\to\beta_A|A\rangle+\beta_B|B\rangle+a$, apart from the known time-dependent phases, with $a\in\operatorname{span}\{|C'_1\rangle,|C'_2\rangle\}$. Pairing with $\Gamma_A$ and $\Gamma_B$ gives
\begin{equation}
P_1=|\beta_A|^2=\frac{40|\mu_5|^2}{|a_A|^2},\qquad P_2=|\beta_B|^2=\frac{40|\mu_5|^2}{|a_B|^2}.
\label{eq:F-P12-def}
\end{equation}
Using
\begin{equation}
|\Gamma(ix)|^2=\frac{\pi}{x\sinh(\pi x)},\qquad |\Gamma(1+ix)|^2=\frac{\pi x}{\sinh(\pi x)},
\label{eq:F-gamma-identities}
\end{equation}
these expressions reduce to
\begin{equation}
P_1=\frac{1+q^4}{Z},\qquad P_2=\frac{q^2+q^6}{Z},\qquad Z=1+q^2+q^4+q^6+q^8.
\label{eq:F-P12}
\end{equation}
The dependence on the level spacings drops out because positive real level differences raised to the power $s=i/\nu$ have unit modulus.

For $\Gamma_C$, Eq.~\eqref{eq:F-mGamma} gives $\langle I_{\Gamma_C},\psi\rangle=0$. Using the late-time form in Eq.~\eqref{eq:F-asympC}, this becomes
\begin{equation}
\langle g_C,a\rangle=0.
\label{eq:F-orthog}
\end{equation}
Thus $g_C$ fixes the direction of the final vector in the degenerate subspace. Pairing with $\Gamma_{\widetilde C}$ fixes its norm. Using Eqs.~\eqref{eq:F-normgC} and \eqref{eq:F-wronskian} gives
\begin{equation}
W\equiv P_3+P_4=q^4\frac{\sinh(\pi/\nu)}{\sinh(5\pi/\nu)}=\frac{q^8}{Z}.
\label{eq:F-W}
\end{equation}
Together with Eq.~\eqref{eq:F-P12}, this gives $P_1+P_2+W=1$.

Write $g_C=g_1|C'_1\rangle+g_2|C'_2\rangle$. Equation~\eqref{eq:F-orthog} implies that $a$ is proportional to $-\overline{g_2}|C'_1\rangle+\overline{g_1}|C'_2\rangle$. The conditional probability of $C'_1$ within the degenerate subspace is 
\begin{equation}
\mathcal R\equiv\frac{P_3}{W}=\frac{|g_2|^2}{|g_1|^2+|g_2|^2}=|F(2s,-s;-2s;z)|^2.
\label{eq:F-R}
\end{equation}
Euler's transformation and $s=i/\nu$ give
\begin{equation}
\mathcal R=\left|{}_2F_1\left(\frac{i}{\nu},\frac{4i}{\nu};\frac{2i}{\nu};z\right)\right|^2.
\label{eq:F-R2F1}
\end{equation}
The four transition probabilities are 
\begin{equation}
(P_1,P_2,P_3,P_4)=\frac{1}{Z}\left(1+q^4,\ q^2+q^6,\ q^8\mathcal R,\ q^8(1-\mathcal R)\right).
\label{eq:F-probs}
\end{equation}

The probabilities $P_1$, $P_2$, and the total weight $P_3+P_4$ depend only on the sweep parameter $\nu$. The relative level spacing enters only through $\mathcal R$ and determines how the degenerate weight is divided between $C'_1$ and $C'_2$.

\subsection{Limits and checks}
\label{subsec:F-checks}

In the sudden limit $\nu\to\infty$, one has $q\to1$ and $\mathcal R\to1$, and Eq.~\eqref{eq:F-probs} gives $(P_1,P_2,P_3,P_4)\to(2/5,2/5,1/5,0)$, which reproduces the probabilities in the initial state. In the slow-sweep limit $\nu\to0^+$, $q\to0$ and $P_1\to1$.

For small positive $z$, Eq.~\eqref{eq:F-unitarity} gives
\begin{equation}
1-\mathcal R=\frac{2z^2}{\nu^2+4}+O(z^3).
\label{eq:F-small-z}
\end{equation}
At $z=0$, the states $A$ and $B$ are degenerate and exchange symmetry instead gives $P_1=P_2$. The late-time asymptotic evaluation for distinct levels assumes $t(\epsilon_2-\epsilon_1)\gg1$, so the limits $t\to\infty$ and $z\to0$ do not commute.

The structure of Eq.~\eqref{eq:F-probs} follows directly from the contour representation. The factors of $q$ arise from the branch phases of the Yang--Yang integrand. The dependence on $z$ comes from the finite $v$ integration between $\epsilon_1$ and $\epsilon_2$, which gives the hypergeometric function in Eq.~\eqref{eq:F-R2F1}. Thus the probabilities of the distinct final energies depend only on the inverse-time sweep parameter, while the color composition within the degenerate final-energy subspace retains a dependence on the relative level spacings.

As checks, the critical points of Eqs.~\eqref{eq:F-bethe-red-w} and \eqref{eq:F-bethe-red-v} reproduce the spectrum of $H_4(t)$, the reduced contour integrals solve the four-state Schr\"odinger equation after analytic continuation from their convergence domain, and direct numerical evolution of Eq.~\eqref{eq:F-H4} from $\psi_{\rm in}$ reproduces Eq.~\eqref{eq:F-probs}. In this sector the contour construction determines both the asymptotic transition probabilities and the integration cycles associated with the prescribed strong-coupling initial state.

\subsection{Integrability and comparison with earlier models}
\label{subsec:F-integrability}

The Hamiltonian in Eq.~\eqref{eq:F-H4} has the hyperbolic Landau--Zener form $H_4(t)=D-V/(\nu t)$. It is Type~1 in the classification of parameter-dependent commuting matrices~\cite{OwusuYuzbashyan2011Types,YuzbashyanShastry2013Types,Patra2015LZ,Shastry2026Weyl}. To establish the type, set $x=-1/(\nu t)$ and write
\begin{equation}
\begin{aligned}
\mathcal H(x)&=D+xV,\qquad D=\operatorname{diag}(a,b,0,0),\\
a&=2(\epsilon_1-\epsilon_3),\quad b=2(\epsilon_2-\epsilon_3),\quad d=a-b.
\end{aligned}
\label{eq:F-linear-family}
\end{equation}
Two independent commuting partners, linear in $x$, are
\begin{equation}
Q_1(x)=\begin{pmatrix}
d+2x&2x&\sqrt2 x&0\\
2x&-d+2x&\sqrt2 x&0\\
\sqrt2 x&\sqrt2 x&x-(a+b)/2&-d/\sqrt2\\
0&0&-d/\sqrt2&0
\end{pmatrix},
\label{eq:F-Q1}
\end{equation}
\begin{equation}
Q_2(x)=\begin{pmatrix}
a(d+x)&ax&\sqrt2 dx&-dx\\
ax&(2a-b)x&0&0\\
\sqrt2 dx&0&(a+b)x&\sqrt2 dx\\
-dx&0&\sqrt2 dx&0
\end{pmatrix}.
\label{eq:F-Q2}
\end{equation}
Direct calculation gives $[\mathcal H,Q_1]=[\mathcal H,Q_2]=[Q_1,Q_2]=0$ for all $x$. Since $\epsilon_1<\epsilon_2<\epsilon_3$, one has $ab(a-b)\ne0$. The only constant matrix that commutes with both $D$ and $V$ is a scalar multiple of the identity. Commutation with $D$ restricts it to two one-dimensional blocks and one two-dimensional block, while the couplings in $V$ force all three blocks to be the same scalar. For a general Hermitian matrix of the form $A+xB$, solving $[D,A]=[V,B]=0$ and $[D,B]+[V,A]=0$ gives
\begin{equation}
A+xB=(c_0+c_1x)I+c_2\mathcal H(x)+c_3Q_1(x)+c_4Q_2(x),
\label{eq:F-commutant}
\end{equation}
with real constants $c_j$. Apart from multiples of the identity of the form $(c_0+c_1x)I$, there are three independent commuting matrices linear in $x$, including $\mathcal H(x)$. This is the maximum for $N=4$, so $N-M=3$ and $M=1$. The Type~1 classification refers to this family of parameter-dependent matrices. The time-dependent solution follows from the compatible Knizhnik--Zamolodchikov equations.

To our knowledge, this four-state example has not previously been identified as an exactly solvable hyperbolic Landau--Zener problem. It differs from the two four-state models in Ref.~\cite{Barik2025HLZ}. The coefficient of $1/t$ has eigenvalue multiplicities $(2,1,1)$ in the present model. In the four-site spin-$1/2$ and two-site spin-$3/2$ models of Ref.~\cite{Barik2025HLZ}, these multiplicities are $(3,1)$ and $(1,1,1,1)$, respectively. The present model cannot be mapped to either example by a constant change of basis, an overall rescaling, and the addition of a scalar Hamiltonian.

The multichannel models of Ref.~\cite{Sinitsyn2014PRA} provide another comparison. The change of variables $t=\tau^2/2$ maps the Hamiltonian $B\tau+C/\tau$ to $B+C/(2t)$ and leaves the transition probabilities unchanged for evolution on positive times. For the solvable family of arbitrary dimension in Appendix~B of Ref.~\cite{Sinitsyn2014PRA}, $C$ has rank one. In contrast, $V$ has spectrum $\{5,3,0,0\}$ and cannot be made rank one by a scalar shift. Transition probabilities expressed in terms of hypergeometric functions were also obtained in the three-state Landau--Zener--Coulomb model~\cite{LinSinitsyn2014LZC}. In the present model, the Gauss hypergeometric function determines how the final probability is divided between two degenerate states with different color distributions. Equation~\eqref{eq:F-probs} gives all four probabilities for the initial state in Eq.~\eqref{eq:F-initial-state}. We do not evaluate the probabilities for the other initial eigenstates.

Time-dependent integrability also constrains the dependence on the single-particle energies. The zero-curvature condition allows an evolution path to be deformed without changing its endpoints, provided no singularities are crossed. If the auxiliary evolution connecting different parameter values at the asymptotic endpoints only changes phases, the transition probabilities are unchanged~\cite{Sinitsyn2018}. For example, in the inverse-time two-component BCS model, the late-time occupation probabilities depend on the ordering of the levels and the sweep parameter, but not on the level spacings~\cite{Li2018Annealing}. The relative phases of the outgoing wavefunction do depend on the level spacings~\cite{Zabalo2022}.

For our model, at fixed $\nu$ and $\epsilon_1<\epsilon_2<\epsilon_3$, Eq.~\eqref{eq:F-probs} gives spectrum-independent $P_1$, $P_2$, and $P_3+P_4=q^8/Z$. The last quantity is the probability of ending in the two-dimensional final eigenspace, not the normalization $\sum_{j=1}^{4}P_j=1$. The individual probabilities $P_3$ and $P_4$ depend on the spacing ratio $z$ through $\mathcal R$. Thus, the probabilities for distinct final energies are independent of the spectrum, while the probabilities for the two color states at the same energy are not. This agrees with the path-deformation argument that auxiliary evolution within a degenerate final subspace can mix the basis states instead of merely changing their phases. Such a rotation changes the individual probabilities but preserves their sum.

\section{Reduction to the ordinary BCS model}
\label{app:rank-one-bcs}

The ordinary two-component reduced BCS model is recovered from the present construction by restricting to the sector $N_u=N_v=0$, while retaining the $N_w=M$ roots associated with the first simple root. On an even level, the corresponding lowering operator is $f_1^{(j)}=E_{10}^{(j)}=P^\dagger_{j1}$. The only active local states are $|0\rangle_j$ and $P^\dagger_{j1}|0\rangle_j$, which can be identified with the two states of an Anderson pseudospin, $|\downarrow\rangle_j=|0\rangle_j$ and $|\uparrow\rangle_j=P^\dagger_{j1}|0\rangle_j$. Odd levels are inactive in this subsector and play the role of blocked levels.

With $N_u=N_v=0$, the nested Bethe equations reduce to
\begin{equation}
\frac{2}{g}+\sum_{j\in\mathcal J_e}\frac{1}{w_a-\epsilon_j}-2\sum_{\substack{b=1\\b\neq a}}^{M}\frac{1}{w_a-w_b}=0,\qquad a=1,\ldots,M.
\end{equation}
These are the Richardson--Gaudin equations of the ordinary two-component reduced BCS model. The corresponding root-dependent master function is
\begin{equation}
S_{\mathrm{BCS}}=2\nu t\sum_{a=1}^{M}w_a+\sum_{a=1}^{M}\sum_{j\in\mathcal J_e}\log(\epsilon_j-w_a)-2\sum_{1\leq a<b\leq M}\log(w_a-w_b).
\end{equation}
Equivalently, defining $s_j^+=P^\dagger_{j1}$, $s_j^-=P_{j1}$, $s_j^z=\frac12\left(N_j-1\right)$, and $S^\pm=\sum_{j\in\mathcal J_e}s_j^\pm$, the Hamiltonian restricted to this sector is $H_{\mathrm{BCS}}(t)=2\sum_{j\in\mathcal J_e}\epsilon_j s_j^z-(\nu t)^{-1}S^+S^-$, up to an additive scalar.

Thus, when $N_u=N_v=0$, the nested $\mathfrak{sl}(4)$ problem reduces exactly to the inverse-time two-component BCS model. For the maximal-spin initial state, the long-time solution is the exact result obtained by Zabalo \textit{et al.}~\cite{Zabalo2022}. If the active levels are ordered by increasing energy and $\mathcal A=\{a_1,\ldots,a_M\}$ denotes a set of occupied levels, the corresponding late-time amplitudes have the form
\begin{equation}
c_{\mathcal A}=\mathcal N\,e^{i\varphi_{\mathcal A}}\exp\left[-\frac{\pi}{\nu}\sum_{a\in\mathcal A}a\right],
\end{equation}
where $\varphi_{\mathcal A}$ contains the scattering phases and $\mathcal N$ is a normalization factor. Consequently, the probabilities are
\begin{equation}
P(\mathcal A)=\frac{\exp\left[-\frac{2\pi}{\nu}\sum_{a\in\mathcal A}a\right]}{\displaystyle\sum_{|\mathcal A'|=M}\exp\left[-\frac{2\pi}{\nu}\sum_{a\in\mathcal A'}a\right]}.
\end{equation}
This is precisely the BCS result relevant for the rank-one subsector considered here. The additional root families $u$ and $v$ are required only for the genuinely nested color dynamics and do not participate in this reduction.
\end{appendix}

\bibliography{references}

@article{Sinitsyn2018,
  author  = {Sinitsyn, N. A. and Yuzbashyan, E. A. and Chernyak, V. Y.
             and Patra, A. and Sun, C.},
  title   = {Integrable Time-Dependent Quantum {Hamiltonians}},
  journal = {Physical Review Letters},
  volume  = {120},
  pages   = {190402},
  year    = {2018},
  doi     = {10.1103/PhysRevLett.120.190402}
}

@article{Yuzbashyan2018,
  author  = {Yuzbashyan, E. A.},
  title   = {Integrable Time-Dependent {Hamiltonians}, Solvable {Landau--Zener} Models and {Gaudin} Magnets},
  journal = {Annals of Physics},
  volume  = {392},
  pages   = {323--339},
  year    = {2018},
  doi     = {10.1016/j.aop.2018.01.017}
}

@article{Zabalo2022,
  author       = {Zabalo, A. and Wu, A.-K. and Pixley, J. H. and Yuzbashyan, E. A.},
  title        = {Nonlocality as the Source of Purely Quantum Dynamics of {BCS} Superconductors},
  journal      = {Physical Review B},
  volume       = {106},
  pages        = {104513},
  year         = {2022},
  doi          = {10.1103/PhysRevB.106.104513},
  eprint       = {2208.07320},
  archivePrefix = {arXiv}
}

@article{Knizhnik1984,
  author  = {Knizhnik, V. G. and Zamolodchikov, A. B.},
  title   = {Current Algebra and {Wess--Zumino} Model in Two Dimensions},
  journal = {Nuclear Physics B},
  volume  = {247},
  pages   = {83--103},
  year    = {1984},
  doi     = {10.1016/0550-3213(84)90374-2}
}

@article{Schechtman1990,
  author  = {Schechtman, V. V. and Varchenko, A. N.},
  title   = {Hypergeometric Solutions of {Knizhnik--Zamolodchikov} Equations},
  journal = {Letters in Mathematical Physics},
  volume  = {20},
  pages   = {279--283},
  year    = {1990},
  doi     = {10.1007/BF00626523}
}

@article{Feigin1994,
  author  = {Feigin, B. and Frenkel, E. and Reshetikhin, N.},
  title   = {{Gaudin} Model, {Bethe} Ansatz and Critical Level},
  journal = {Communications in Mathematical Physics},
  volume  = {166},
  pages   = {27--62},
  year    = {1994},
  doi     = {10.1007/BF02099300}
}

@article{Babujian1994,
  author  = {Babujian, H. M. and Flume, R.},
  title   = {Off-Shell {Bethe} Ansatz Equation for {Gaudin} Magnets and Solutions of {Knizhnik--Zamolodchikov} Equations},
  journal = {Modern Physics Letters A},
  volume  = {9},
  number  = {22},
  pages   = {2029--2040},
  year    = {1994},
  doi     = {10.1142/S0217732394001891}
}

@article{Richardson1964,
  author  = {Richardson, R. W. and Sherman, N.},
  title   = {Exact Eigenstates of the Pairing-Force {Hamiltonian}},
  journal = {Nuclear Physics},
  volume  = {52},
  pages   = {221--238},
  year    = {1964},
  doi     = {10.1016/0029-5582(64)90687-X}
}

@article{Richardson1965II,
  author  = {Richardson, R. W.},
  title   = {Exact Eigenstates of the Pairing-Force {Hamiltonian}. {II}},
  journal = {Journal of Mathematical Physics},
  volume  = {6},
  pages   = {1034--1051},
  year    = {1965},
  doi     = {10.1063/1.1704367}
}

@article{Gaudin1976, author={M. Gaudin}, title={Diagonalisation d'une classe d'hamiltoniens de spin}, journal={J. Phys. France}, volume={37}, pages={1087}, year={1976}}

@article{Dukelsky2004,
  author  = {Dukelsky, J. and Pittel, S. and Sierra, G.},
  title   = {Colloquium: Exactly Solvable {Richardson--Gaudin} Models for Many-Body Quantum Systems},
  journal = {Reviews of Modern Physics},
  volume  = {76},
  pages   = {643--662},
  year    = {2004},
  doi     = {10.1103/RevModPhys.76.643}
}

@book{Gaudin2014Bethe,
  author    = {Gaudin, M.},
  title     = {The {Bethe} Wavefunction},
  publisher = {Cambridge University Press},
  address   = {Cambridge},
  year      = {2014},
  doi       = {10.1017/CBO9781107053885}
}

@article{Sklyanin1989Gaudin,
  author  = {Sklyanin, E. K.},
  title   = {Separation of Variables in the {Gaudin} Model},
  journal = {Journal of Soviet Mathematics},
  volume  = {47},
  pages   = {2473--2488},
  year    = {1989},
  doi     = {10.1007/BF01840429}
}

@article{Errea2009,
  author  = {Errea, B. and Dukelsky, J. and Ortiz, G.},
  title   = {Breached Pairing in Trapped Three-Color Atomic {Fermi} Gases},
  journal = {Physical Review A},
  volume  = {79},
  pages   = {051603},
  year    = {2009},
  doi     = {10.1103/PhysRevA.79.051603}
}

@article{LermaErrea2007,
  author  = {Lerma H., S. and Errea, B.},
  title   = {{SU(3)} {Richardson--Gaudin} Models: Three-Level Systems},
  journal = {Journal of Physics A: Mathematical and Theoretical},
  volume  = {40},
  number  = {15},
  pages   = {4125--4140},
  year    = {2007},
  doi     = {10.1088/1751-8113/40/15/005}
}

@article{Williams2009,
  author  = {Williams, J. R. and Hazlett, E. L. and Huckans, J. H.
             and Stites, R. W. and Zhang, Y. and O'Hara, K. M.},
  title   = {Evidence for an Excited-State {Efimov} Trimer in a Three-Component {Fermi} Gas},
  journal = {Physical Review Letters},
  volume  = {103},
  pages   = {130404},
  year    = {2009},
  doi     = {10.1103/PhysRevLett.103.130404}
}

@book{Varchenko,
  author    = {Varchenko, A. N.},
  title     = {Multidimensional Hypergeometric Functions and Representation Theory of {Lie} Algebras and Quantum Groups},
  publisher = {World Scientific},
  address   = {Singapore},
  year      = {1995},
  doi       = {10.1142/2467}
}

@incollection{humphreys1972representation,
  title={Representation theory},
  author={Humphreys, James E},
  booktitle={Introduction to Lie Algebras and Representation Theory},
  pages={107--144},
  year={1972},
  publisher={Springer}
}

@article{he2006superfluidity,
  title={Superfluidity in a three-flavor {Fermi} gas with {SU(3)} symmetry},
  author={He, Lianyi and Jin, Meng and Zhuang, Pengfei},
  journal={Physical Review A—Atomic, Molecular, and Optical Physics},
  volume={74},
  number={3},
  pages={033604},
  year={2006},
  publisher={APS}
}

@article{chang2006superfluid,
  title={Superfluid Pairing in the Three Component {Fermi} Gas},
  author={Chang, SY and Pandharipande, VR},
  journal={arXiv preprint physics/0607008},
  year={2006}
}

@article{salom2019generalized,
  title={Generalized sl(2) {Gaudin} algebra and corresponding {Knizhnik--Zamolodchikov} equation},
  author={Salom, I and Manojlovi{\'c}, Nenad and Ant{\'o}nio, N Cirilo},
  journal={Nuclear Physics B},
  volume={939},
  pages={358--371},
  year={2019},
  publisher={Elsevier}
}

@article{Barik2025HLZ,
  author = {Barik, Suvendu and Bakker, Lieuwe and Gritsev, Vladimir and Yuzbashyan, Emil A.},
  title = {{Knizhnik--Zamolodchikov} equations and integrable hyperbolic {Landau--Zener} models},
  journal = {SciPost Physics},
  volume = {18},
  pages = {212},
  year = {2025},
  doi = {10.21468/SciPostPhys.18.6.212},
  eprint = {2409.17053},
  archivePrefix = {arXiv}
}

@article{Sinitsyn2014PRA,
  author = {Sinitsyn, N. A.},
  title = {Exact results for models of multichannel quantum nonadiabatic transitions},
  journal = {Physical Review A},
  volume = {90},
  pages = {062509},
  year = {2014},
  doi = {10.1103/PhysRevA.90.062509},
  eprint = {1411.4307},
  archivePrefix = {arXiv}
}

@article{LinSinitsyn2014LZC,
  author = {Lin, Jeffmin and Sinitsyn, N. A.},
  title = {Exact transition probabilities in the three-state {Landau--Zener--Coulomb} model},
  journal = {Journal of Physics A: Mathematical and Theoretical},
  volume = {47},
  pages = {015301},
  year = {2014},
  doi = {10.1088/1751-8113/47/1/015301},
  eprint = {1310.7245},
  archivePrefix = {arXiv}
}

@article{YuzbashyanShastry2013Types,
  author = {Yuzbashyan, Emil A. and Shastry, B. Sriram},
  title = {Quantum integrability in systems with finite number of levels},
  journal = {Journal of Statistical Physics},
  volume = {150},
  pages = {704},
  year = {2013},
  doi = {10.1007/s10955-013-0689-9},
  eprint = {1111.3375},
  archivePrefix = {arXiv}
}

@article{Patra2015LZ,
  author = {Patra, Aniket and Yuzbashyan, Emil A.},
  title = {Quantum integrability in the multistate {Landau--Zener} problem},
  journal = {Journal of Physics A: Mathematical and Theoretical},
  volume = {48},
  pages = {245303},
  year = {2015},
  doi = {10.1088/1751-8113/48/24/245303},
  eprint = {1412.4926},
  archivePrefix = {arXiv}
}

@article{Li2018Annealing,
  author = {Li, Fuxiang and Chernyak, V. Y. and Sinitsyn, N. A.},
  title = {Quantum annealing and thermalization: insights from integrability},
  journal = {Physical Review Letters},
  volume = {121},
  pages = {190601},
  year = {2018},
  doi = {10.1103/PhysRevLett.121.190601},
  eprint = {1804.00371},
  archivePrefix = {arXiv}
}

@article{Rylands2021Loschmidt,
  author = {Rylands, Colin and Yuzbashyan, Emil A. and Gurarie, Victor and Zabalo, Aidan and Galitski, Victor},
  title = {{Loschmidt} echo of far-from-equilibrium fermionic superfluids},
  journal = {Annals of Physics},
  volume = {435},
  pages = {168554},
  year = {2021},
  doi = {10.1016/j.aop.2021.168554}
}

@article{Gaur2022Loschmidt,
  author = {Gaur, Sankalp and Gurarie, Victor and Yuzbashyan, Emil A.},
  title = {Singularities in the {Loschmidt} echo of quenched topological superconductors},
  journal = {Physical Review B},
  volume = {106},
  pages = {L220506},
  year = {2022},
  doi = {10.1103/PhysRevB.106.L220506}
}

@article{Gaur2026SFF,
  author = {Gaur, Sankalp and Yuzbashyan, Emil A. and Gurarie, Victor},
  title = {Nontrivial saddle points for spectral form factors of flat band superconductors},
  journal = {Journal of Physics A: Mathematical and Theoretical},
  volume = {59},
  number = {26},
  pages = {265001},
  year = {2026},
  doi = {10.1088/1751-8121/ae7eb4}
}

@article{Shastry2026Weyl,
  author = {Shastry, B. Sriram and Yuzbashyan, Emil A. and Patra, Aniket},
  title = {{Weyl}'s relations, integrable matrix models and quantum computation},
  journal = {Physical Review A},
  volume = {113},
  pages = {032422},
  year = {2026},
  doi = {10.1103/vvky-3ghn}
}

@article{OwusuYuzbashyan2011Types,
  author = {Owusu, Haile K. and Yuzbashyan, Emil A.},
  title = {Classification of parameter-dependent quantum integrable models, their parameterization, exact solution, and other properties},
  journal = {Journal of Physics A: Mathematical and Theoretical},
  volume = {44},
  pages = {395302},
  year = {2011},
  doi = {10.1088/1751-8113/44/39/395302}
}

@article{Babujian1993,
  author  = {Babujian, H. M.},
  title   = {Off-shell {Bethe} ansatz equations and {N}-point correlators in the {SU(2)} {WZNW} theory},
  journal = {Journal of Physics A: Mathematical and General},
  volume  = {26},
  pages   = {6981--6990},
  year    = {1993},
  doi     = {10.1088/0305-4470/26/23/037}
}

@article{BabujianKitaev1998,
  author  = {Babujian, H. M. and Kitaev, A. V.},
  title   = {Generalized {Knizhnik--Zamolodchikov} equations and isomonodromy quantization of the equations integrable via the {Inverse Scattering Transform}: {Maxwell--Bloch} system with pumping},
  journal = {Journal of Mathematical Physics},
  volume  = {39},
  pages   = {2499--2506},
  year    = {1998},
  doi     = {10.1063/1.532404}
}

@article{Fioretto2014,
  author  = {Fioretto, D. and Caux, J.-S. and Gritsev, V.},
  title   = {Exact out-of-equilibrium central spin dynamics from integrability},
  journal = {New Journal of Physics},
  volume  = {16},
  pages   = {043024},
  year    = {2014},
  doi     = {10.1088/1367-2630/16/4/043024}
}

\end{document}